\ifx\XeTeXrevision\undefined\pdfoutput=1\fi
\documentclass[10pt,twocolumn]{article}

\usepackage[margin=0.72in]{geometry}
\usepackage{times}
\usepackage{amsmath,amssymb,amsthm}
\usepackage{booktabs}
\usepackage{graphicx}
\usepackage{xcolor}
\usepackage{hyperref}
\usepackage{algorithm}
\usepackage{algorithmic}
\usepackage{enumitem}
\usepackage{microtype}
\usepackage{subcaption}

\hypersetup{
  colorlinks=true,
  linkcolor=blue!60!black,
  citecolor=blue!60!black,
  urlcolor=blue!60!black
}

\newtheorem{theorem}{Theorem}
\newtheorem{lemma}{Lemma}

\newtheorem{remark}{Remark}
\theoremstyle{definition}

\newcommand{\OPT}{\mathrm{OPT}}
\newcommand{\Cost}{\mathrm{Cost}}
\newcommand{\LSR}{\mathrm{LSR}}
\newcommand{\NetLSR}{\mathrm{NetLSR}}
\newcommand{\OvlLSR}{\mathrm{OvlLSR}}

\title{\Large\bf Shallow-Recompute, Deep-Offload: The Telescoping Value Law and\\Contiguous Split Architecture for Multi-Tier LLM Prefix Caching}

\ifdefined\ANONYMOUS
\author{Anonymous Author(s)}
\date{}
\else
\author{
  Yuyang Zhang\\
  \small Chengdu University of Technology\\
  \small \texttt{https://github.com/OdeenChang/multitier-prefix-cache}
}
\date{December 2026}
\fi

\begin{document}
\maketitle

\begin{abstract}
Multi-tier KV-cache hierarchies---spanning GPU HBM, host DRAM/RDMA, and NVMe SSDs---extend prefix reuse across multi-turn and agentic LLM workloads. However, uniform offloading baselines (such as \textsc{Blind-PC+PC}, which offloads evicted prefix blocks without depth filtering) treat shallow and deep KV blocks identically. Under the depth-linear convexity of Transformer prefill ($c(d) = \alpha + \beta d$), we prove two multi-tier pathologies: (i)~\emph{unbounded negative utility} (Theorem~\ref{thm:blind}), where blind Tier-2 offloading performs arbitrarily worse than HBM-only serving as $\tau_r/\alpha$ grows even with infinite Tier-2 capacity and zero write penalty (collapsing to $-49.52\%$ and $-30.78\%$ $\NetLSR$ on Mooncake Copy-Keep NVMe and $-34.5\text{ pp}$ below HBM-only on \textsc{chutes} 604M); and (ii)~\emph{failure of uncapped single-tier cost-aware eviction} (Theorem~\ref{thm:telescope}), where lifting uncapped single-tier Landlord ($w_1=c(b)$) into HBM over-protects Tier-2-backed blocks by an exact $\Omega(c_{\max}/\tau_r)$ factor in the weighted single-object model (verified up to $94.6\times$) while inflating logical SSD writes on production traces.

We resolve both pathologies via the \emph{Exact $K$-Tier Telescoping Value Decomposition}: $c(b) = \sum_{m=1}^{K} v_m(b)$ with $v_m(b) = (\min(c(b), \tau_m) - \tau_{m-1})_+$ across $K$ physical cache tiers ($0 = \tau_0 < \tau_1 < \dots < \tau_{K-1} < \tau_K = \infty$, with recomputation as the fallback endpoint). This additive identity establishes \emph{Inverted Tier Specialization}: HBM marginal read-miss value saturates at $\tau_1$, whereas Tier-$m$ ($m \ge 2$) value is zero below critical depth $d_{m-1}^*$ and grows linearly above it. Crucially, unlike single-tier gap-tolerant caching---which requires non-contiguous attention kernels (MSA)---multi-tier depth splitting enables \emph{Contiguous Depth-Split} (\textsc{ContigSplit}): HBM remains 100\% stock prefix-closed (turning Radix leaf-first eviction from a single-tier liability into a natural shallow-pinning mechanism), while Tier-2 serves a single contiguous deep segment $[s_2, e_2)$ per request. On restore, the GPU recomputes shallow prefix $[h_1, s_2)$ \emph{in parallel} with Tier-2 reading $[s_2, e_2)$, stitching a contiguous causal prefix $[0, e_2)$ with \emph{zero custom attention kernels}. Under exact additive net-cost models, we prove zero-MSA equivalence $\OPT_{\mathrm{PC,ContigSplit}} = \OPT_{\mathrm{GT,GT}}$ on equal-length alternating chains along with explicit write-payback and capacity-starvation conditions (Theorem~\ref{thm:contig}), exact discrete minimax parallel overlap dominance (Theorem~\ref{thm:overlap}), and abstract $K$-tier HBM-inserting demand-paging competitive bounds for virtual telescoping projections with Ski-Rental write admission (Theorem~\ref{thm:online}). Across four production traces (1.26B blocks), zero-MSA \textsc{ContigSplit-APL} outperforms \textsc{Blind-PC+PC} by $+10.35$ to $+53.49\text{ pp}$ $\NetLSR$ on NVMe while cutting logical SSD writes by $87.8\%$--$99.5\%$; gap-tolerant \textsc{Telescope-3Tier-APL} extends to 3-tier HBM+RDMA+NVMe ($-81.1\%$ to $-97.9\%$ logical NVMe writes on \textsc{freeinference}/\textsc{chutes}); in 1,400 event-accurate True-CRN closed-loop runs (including a paired serial overlap ablation), \textsc{ContigSplit-LRU} reduces burst SLA exceedance ($>5\text{ s}$) to $0/20$ seeds at both \textsc{Homog} $0.6/\text{s}$ and \textsc{Hetero} $1.2/\text{s}$ (vs.\ $19/20$ and $18/20$ for \textsc{Blind-PC+PC}) while raising in-window completed throughput by $+48.0\%$ at \textsc{Homog} $0.8/\text{s}$ ($+54.7\%$ at $1.0/\text{s}$) and $+43.1\%$ at \textsc{Hetero} $2.0/\text{s}$; and a physical RTX~5060 + Samsung NVMe prototype on stock \texttt{Qwen2.5-7B-Instruct} confirms wall-clock parallel overlap ($343.8\text{ ms}$ vs.\ $382.8\text{ ms}$ full-NVMe and $5170.7\text{ ms}$ full-GPU at $L=8192$, $100\%$ checked top-1 agreement).
\end{abstract}

\section{Introduction}
\label{sec:intro}
Long-context multi-turn agents, coding assistants, and tool-use pipelines repeatedly revisit long prompt prefixes across turns. Because GPU HBM is scarce, production LLM serving engines pair HBM with larger secondary tiers---host DRAM, disaggregated RDMA pools, and NVMe flash SSDs---as in Mooncake~\cite{qin2025mooncake}, LMCache~\cite{liu2025lmcache}, CachedAttention~\cite{gao2024cachedattention}, py-kvcache~\cite{kanichai2026pykvcache}, and Tutti~\cite{qiu2026tutti}. In parallel, SSD write volume has become a first-order bottleneck, as continuous KV-cache offloading can exhaust datacenter NVMe drives within months~\cite{irawan2026gandalf}.

Prior theoretical work on single-tier HBM prefix caching~\cite{zhang2026convexity} established that causal attention induces a \emph{depth-linear marginal recomputation cost} $c(d) = \alpha + \beta d$ per KV block at depth $d$: shallow blocks near the prompt root are cheap to recompute, while deep blocks near the tail are quadratically expensive in aggregate. Yet in a single-tier HBM cache, exploiting this convexity to beat standard Radix prefix-closure required \emph{gap-tolerant} non-contiguous attention kernels (MSA) to retain deep blocks without their shallow ancestors.

This paper demonstrates that moving from single-tier HBM to \emph{multi-tier} KV hierarchies fundamentally changes both the marginal eviction value of blocks and the systems architecture required to exploit convexity. Three multi-tier phenomena arise:

\begin{enumerate}[leftmargin=*,nosep]
  \item \textbf{Uniform multi-tier offloading can be strictly worse than HBM-only serving.} A uniform depth-agnostic baseline (\textsc{Blind-PC+PC}, which offloads evicted prefix blocks and reads back every Tier-2 hit) ignores that every block has identical byte size regardless of depth. Reading a shallow block with $c(d) < \tau_r$ from NVMe or RDMA costs \emph{more latency} than recomputing it on the GPU---while inflating logical SSD writes and saturating shared NVMe bandwidth. On production NVMe workloads, \textsc{Blind-PC+PC} loses $-34.5\text{ pp}$ to $-52.5\text{ pp}$ $\NetLSR$ relative to HBM-only serving (\S\ref{sec:eval_4trace}). (Production engines such as HiCache also incorporate frequency/hotness heuristics; our experiments explicitly compare against reuse-only \textsc{FreqGate-LRU}.)
  \item \textbf{Uncapped single-tier cost-aware eviction fails in multi-tier hierarchies.} Lifting single-tier depth-weighted Landlord ($w(b)=c(b)$)~\cite{zhang2026convexity,young1994landlord} directly into both tiers (\textsc{Sym-Landlord}, an uncapped two-tier extension of~\cite{zhang2026convexity}) is provably suboptimal: once a deep block is backed in Tier-2, evicting it from HBM increases its next-access latency by $\tau_1$, \emph{not} $c(b)$. Giving backed deep blocks uncapped HBM credit causes HBM to thrash boundary blocks by $\Omega(c_{\max}/\tau_1)$ in the weighted single-object model (Theorem~\ref{thm:telescope}) while increasing logical SSD writes on production traces.
  \item \textbf{Prefix-closure in HBM becomes a zero-MSA multi-tier asset.} Keeping HBM 100\% stock prefix-closed (Radix tree) naturally pins shared shallow roots in HBM and evicts deep leaves first---directly into Tier-2. Serving a single \emph{contiguous deep segment} $[s_2, e_2)$ from Tier-2 eliminates shallow SSD writes, requires \emph{zero non-contiguous attention kernels}, and unlocks \emph{intra-request parallel GPU-recompute $\Vert$ Tier-2-read overlap} that beats \emph{both} full GPU recompute and full Tier-2 load (Theorems~\ref{thm:contig}--\ref{thm:overlap}).
\end{enumerate}

\paragraph{Contributions.}
\begin{itemize}[leftmargin=*,nosep]
  \item \textbf{Multi-Tier Theory (\S\ref{sec:theory}).} We prove five theorems with explicit hypotheses and boundary checks: (1)~unbounded negative utility of blind offloading (Theorem~\ref{thm:blind}); (2)~the Exact $K$-Tier Telescoping Identity and an $\Omega(c_{\max}/\tau_1)$ single-object separation against uncapped \textsc{Sym-Landlord} (Theorem~\ref{thm:telescope}); (3)~zero-MSA additive-cost equivalence $\OPT_{\mathrm{PC,ContigSplit}} = \OPT_{\mathrm{GT,GT}}$ on equal-length alternating chains, write-payback thresholds, and Tier-2 prefix-closure starvation/partial-prefix tradeoffs (Theorem~\ref{thm:contig}); (4)~the exact discrete Parallel Compute--I/O Overlap Minimax Law (Theorem~\ref{thm:overlap}); and (5)~abstract $K$-tier demand-paging competitive bounds for virtual telescoping projections with Ski-Rental write admission (Theorem~\ref{thm:online}).
  \item \textbf{Zero-MSA Contiguous Split Architecture (\S\ref{sec:arch}).} We distinguish our theoretical virtual-projection algorithm (\textsc{Virtual-Telescope-LL}) from three practical zero-MSA online heuristics (\textsc{ContigSplit-LRU}, eviction-time \textsc{ContigSplit-SR-LL}, and ghost-gated \textsc{ContigSplit-APL}) paired with a token-major NVMe layout compatible with stock FlashAttention/SDPA.
  \item \textbf{Comprehensive Evaluation (\S\ref{sec:eval}).} Across 4 production traces (1.26B blocks, 2-tier and 3-tier), exact HiGHS 2-tier MILP, 1,400 event-accurate True-CRN two-resource closed-loop runs (with paired overlap ablation), and physical RTX~5060 + Samsung NVMe SSD measurements on \texttt{Qwen2.5-7B-Instruct} (plus H100/B200 roofline analysis), we quantify simultaneous gains in $\NetLSR$, P99 latency, in-window completed throughput, and logical SSD write-volume reduction ($87.8\%$--$99.5\%$ for \textsc{ContigSplit-APL}).
\end{itemize}

\section{System Model and Cost Mechanics}
\label{sec:model}
Consider a stream of LLM prefill requests $r_1, \dots, r_N$, where each request $r_t = (b_0, b_1, \dots, b_{L_t-1})$ is a root-to-leaf path of fixed-size KV blocks in a prefix tree $\mathcal{T}$. Block $b_i$ resides at depth $d(b_i) = i \in \{0, 1, \dots, L_t-1\}$.

\paragraph{Depth-Linear Marginal Prefill Cost.}
Computing block $b_i$ given prefix $b_0, \dots, b_{i-1}$ incurs fixed per-block projection/FFN cost $\alpha > 0$ plus causal attention work linear in depth $i$:
\begin{equation}
  c(b_i) = \alpha + \beta \, d(b_i), \qquad \alpha > 0,\; \beta > 0.
  \label{eq:cost}
\end{equation}
Full recomputation cost for length $L$ is $C_{\mathrm{full}}(L) = \sum_{i=0}^{L-1}(\alpha + \beta i) = L\alpha + \tfrac{1}{2}\beta L(L-1)$. Our RTX~5060 measurement on \texttt{Qwen2.5-7B-Instruct} (\S\ref{sec:eval_hw}) fits Eq.~\eqref{eq:cost} across $L=8192$ with $R^2 = 0.99870$.

\paragraph{$K$-Tier Physical Cache Hierarchy and Copy-Keep Semantics.}
We index $K$ physical cache tiers ($m \in \{1, \dots, K\}$, e.g., $K=2$ for HBM+NVMe or $K=3$ for HBM+RDMA+NVMe) with capacities $k_1, \dots, k_K$ (blocks) and per-block read latencies $0 = \tau_0 < \tau_1 < \dots < \tau_{K-1} < \tau_K = \infty$: Tier~1 (HBM) has read latency $\tau_0 = 0$, Tier~$m$ has read latency $\tau_{m-1}$, and recomputation serves as the final fallback endpoint with sentinel $\tau_K = \infty$. Writing a block to Tier~$m$ ($m \ge 2$) incurs logical write cost $\tau_{w,m} \ge 0$.

Because prefix KV blocks are \emph{immutable}, production SSD KV stores (e.g., LMCache, HiCache) use \textbf{Copy-Keep (Write-Once, Read-Many)} retention: reading a block from Tier-2 into HBM keeps its copy in Tier-2 until Tier-2 evicts it, avoiding duplicate writes on subsequent HBM evictions. For completeness, we also evaluate classical \textbf{Exclusive} retention (reading from Tier-2 removes the Tier-2 copy) in our MILP and Mooncake benchmarks; while our MILP and all non-PC online policies enforce strict per-block disjointness, the online prefix-closed \textsc{Blind-PC+PC} Exclusive variant retains shared branching ancestors in Tier-2 while sibling subtrees exist (\S\ref{sec:eval_4trace}).

\paragraph{Evaluation Metrics and Exact Causal Overlap.}
For a request $r_t$ under a two-tier cache $(S_1, S_2)$:
\begin{itemize}[leftmargin=*,nosep]
  \item \textbf{Additive Latency Savings ($\LSR$)} and \textbf{Net Savings ($\NetLSR$)}: Letting $C_{\mathrm{add}} = \sum_t (\text{recompute}_t + \text{read\_io}_t)$ and $W_2$ be total logical Tier-2 block writes,
  \[
    \LSR = 1 - \frac{C_{\mathrm{add}}}{C_{\mathrm{full}}}, \qquad
    \NetLSR = 1 - \frac{C_{\mathrm{add}} + \tau_w W_2}{C_{\mathrm{full}}}.
  \]
  \item \textbf{Zero-MSA Causal Overlap ($\OvlLSR$)}: Under prefix-closed HBM serving $[0, h_1)$ and a single contiguous Tier-2 segment $[s_2, e_2)$ ($h_1 \le s_2 \le e_2 \le L$), shallow gap $[h_1, s_2)$ depends only on $[0, h_1)$ and executes on GPU \emph{concurrently} with Tier-2 reading $[s_2, e_2)$. Trailing turn tokens $[e_2, L)$ causally depend on $[0, e_2)$ and run after stitching, yielding exact causal overlap time:
  \begin{equation}
  \begin{split}
    T_{\mathrm{ovl}}(r_t) &= \max\!\bigl(T_{\mathrm{comp}}(h_1, s_2),\; T_{\mathrm{io}}(s_2, e_2)\bigr) \\
                          &\quad + T_{\mathrm{comp}}(e_2, L).
  \end{split}
    \label{eq:causal_ovl}
  \end{equation}
  In contrast, sequential prefix-closed offloading (\textsc{Blind-PC+PC}) reads $[h_1, e_2)$ before computing $[e_2, L)$ ($T_{\mathrm{ovl}} = T_{\mathrm{io}}(h_1, e_2) + T_{\mathrm{comp}}(e_2, L)$).
\end{itemize}

\section{Theory of Multi-Tier Prefix Caching}
\label{sec:theory}

\subsection{Theorem 1: Unbounded Negative Utility of Blind Offloading}
Define the \emph{critical read depth}
\begin{equation}
  d_r^* = \left\lfloor \frac{\tau_r - \alpha}{\beta} \right\rfloor.
  \label{eq:dr_star}
\end{equation}
Every block at depth $d \le d_r^*$ satisfies $c(d) = \alpha + \beta d \le \tau_r$.

\begin{theorem}[Unbounded Negative Utility of Blind Multi-Tier Offloading]
\label{thm:blind}
Fix $L \ge 1$, $\alpha > 0$, $\beta > 0$, and let $\tau_r > \alpha + \beta(L-1)$ (so $L \le d_r^* + 1$) with write cost $\tau_w \ge 0$, HBM capacity $k_1 = L$, and arbitrary Tier-2 capacity $k_2 \ge 2L$ (including $k_2 = \infty$). Let $\bar{c} = \alpha + \beta(L-1)/2$. On two disjoint chains $A, B$ of length $L$, after warm-up $(A, B)$ followed by $R \ge 1$ alternating measurement rounds $(A, B)^R$:
\begin{align}
  \frac{\Cost(\textsc{Blind}^{\mathrm{CK\text{-}ev}})}{\Cost(\textsc{No-T2})} &= \frac{2RL\tau_r + L\tau_w}{2RL\bar{c}} \xrightarrow{R\to\infty} \frac{\tau_r}{\bar{c}}, \label{eq:thm1_ck}\\
  \frac{\Cost(\textsc{Blind}^{\mathrm{Ex}})}{\Cost(\textsc{No-T2})} &= \frac{\tau_r + \tau_w}{\bar{c}}. \label{eq:thm1_ex}
\end{align}
If Tier-2 is pre-populated with both $A$ and $B$ at measurement start (steady-state Copy-Keep), the ratio equals $\tau_r/\bar{c}$ for every $R \ge 1$. For fixed $L, \alpha, \beta$, both ratios diverge linearly to $+\infty$ as $\tau_r/\alpha \to \infty$, yielding arbitrarily negative $\LSR$ and $\NetLSR$ even when $\tau_w = 0$ and $k_2 = \infty$.
\end{theorem}

\begin{proof}
After warm-up $(A, B)$, HBM holds $B$ for all policies. Under eviction-time write-back, $A$ was evicted to Tier-2 during warm-up while $B$ resides only in HBM. On each of the $2R$ measurement requests, all $L$ blocks miss HBM. \textsc{No-T2} pays $2RL\bar{c}$ total. Under eviction-time Copy-Keep, measurement request~1 ($A$) reads $A$ from Tier-2 ($L\tau_r$) and triggers the one-time eviction write of $B$ ($L\tau_w$); all remaining $2R-1$ requests read from Tier-2 ($L\tau_r$ each) with zero further writes, giving Eq.~\eqref{eq:thm1_ck}. Under pre-populated Copy-Keep, the $+L\tau_w$ term vanishes. Under Exclusive retention, every request reads $L$ blocks and re-writes the $L$ evicted blocks, paying $2RL(\tau_r + \tau_w)$, giving Eq.~\eqref{eq:thm1_ex}.
\end{proof}

\begin{lemma}[Zero-Shallow-Offload Optimality]
\label{lem:zero_shallow}
Starting from empty caches (so every Tier-2 admission pays write cost $\tau_w \ge 0$), under additive net cost there \emph{exists} an offline optimal schedule for $\OPT_{\mathrm{GT,GT}}$ and for $\OPT_{\mathrm{PC,ContigSplit}}$ such that: (i)~no block with $c(b) \le \tau_r$ is ever read from or written to Tier-2 (shallow-end trimming preserves contiguity in $\OPT_{\mathrm{PC,ContigSplit}}$); and (ii)~under Exclusive retention, no block with $c(b) \le \tau_r + \tau_w$ is ever written to Tier-2. Additionally, for $\OPT_{\mathrm{GT,GT}}$ under Copy-Keep retention, (iii)~there exists an optimal schedule in which every block admitted to Tier-2 and read $m \ge 1$ times before eviction satisfies $m(c(b) - \tau_r) > \tau_w$.
\end{lemma}
\begin{proof}
Given any optimal schedule, replacing every Tier-2 read of a block $b$ with $c(b) \le \tau_r$ by GPU recomputation changes latency by $c(b)-\tau_r \le 0$ without violating HBM prefix-closure or contiguous Tier-2 segment feasibility: because $c(d)$ is strictly increasing in depth, all blocks with $c(b) \le \tau_r$ lie at the shallow end $[0, d_r^*]$ of any path, so trimming them from a contiguous segment $[s_2, e_2)$ leaves a single contiguous subsegment $[\max(s_2, d_r^*+1), e_2)$ (or empty). Dropping their Tier-2 writes saves $\tau_w \ge 0$ and frees capacity. Under Exclusive retention, $m$ reads require at least $m$ writes, giving net gain $m(c(b)-\tau_r-\tau_w) \le 0$ whenever $c(b) \le \tau_r + \tau_w$ (again a shallow prefix, preserving contiguity). For $\OPT_{\mathrm{GT,GT}}$ under Copy-Keep, any individual block read $m$ times with $m(c(b)-\tau_r) \le \tau_w$ can be dropped independently without violating contiguity, weakly reducing total cost.
\end{proof}

\subsection{Theorem 2: Exact Telescoping Identity and Failure of Uncapped Single-Tier Eviction}
\begin{theorem}[$K$-Tier Telescoping Identity \& Single-Object Failure of \textsc{Sym-Landlord}]
\label{thm:telescope}
\textbf{(a) Exact Additive Read-Cost Telescoping Identity.} For $K$ physical cache tiers with read latencies $0 = \tau_0 < \tau_1 < \dots < \tau_{K-1} < \tau_K = \infty$ (recomputation as endpoint), define the tier-$m$ marginal value
\begin{equation}
  v_m(b) \triangleq \bigl(\min(c(b), \tau_m) - \tau_{m-1}\bigr)_+, \qquad m = 1, \dots, K.
  \label{eq:telescope}
\end{equation}
Then $\sum_{m=1}^K v_m(b) = c(b)$ holds identically. For any nested union sets $S_1 \subseteq S_2 \subseteq \dots \subseteq S_K$ (where $S_m = \bigcup_{j=1}^m \tilde{S}_j$ for physical tiers $\tilde{S}_1, \dots, \tilde{S}_K$), the exact additive serving latency of block $b$ under optimal read-skipping is
\begin{equation}
  \mathrm{Lat}(b; S_1, \dots, S_K) = \sum_{m=1}^{K} v_m(b)\,\mathbf{1}[b \notin S_m].
  \label{eq:nested_lat}
\end{equation}

\textbf{(b) Weighted Single-Object Separation of Uncapped \textsc{Sym-Landlord}.} Consider the weighted single-object two-tier paging model with HBM capacity $k_1 \ge 2$, Tier-2 capacity $k_2 = \infty$ (Copy-Keep), $\tau_r > 0$, fixed ratio $c_s / \tau_r = 1 + \delta/\tau_r$ ($0 < \delta < \tau_w$), and one Tier-2-backed block $b_D$ with $c(b_D) = M\tau_r$ alongside $k_1$ non-offloaded blocks $s_1, \dots, s_{k_1}$ with $c(s_j) = c_s$. Assume $M\tau_r > 2c_s$ (so at $q=1$, $\lceil k_1/(k_1-1)\rceil c_s = 2c_s < M\tau_r$, guaranteeing that the largest integer $q \ge 1$ satisfying $\lceil qk_1/(k_1-1)\rceil c_s < M\tau_r$ exists for every $k_1 \ge 2$). Under exact Landlord (hit resets credit to full weight; eviction removes min-credit item with oldest-last-use tie-breaking), after common warm-up $(s_{k_1}, s_1, \dots, s_{k_1-1}, b_D)$ followed by $R \ge 1$ rounds of $[(s_{k_1}, s_1, \dots, s_{k_1-1})^q, b_D]$:
\begin{equation}
  \frac{\Cost(\textsc{Sym-Landlord})}{\Cost(\textsc{SplitTier-LL})} = \frac{q k_1 c_s}{k_1 c_s + \tau_r} = \Omega\!\left(\frac{c_{\max}}{\tau_r}\right).
  \label{eq:thm2_sep}
\end{equation}
\end{theorem}

\begin{proof}
\emph{Part (a).} Let $j^* = \min\{m \in \{1, \dots, K\} : b \in S_m\}$ be the fastest physical tier holding $b$, or $j^* = K+1$ if $b \notin S_K$. Optimal read-skipping pays $\min(c(b), \tau_{j^*-1})$ (since $\tau_0 = 0$ and $\tau_K = \infty$). Because $S_1 \subseteq \dots \subseteq S_K$, we have $b \notin S_m \iff m < j^*$, so the RHS of Eq.~\eqref{eq:nested_lat} equals $\sum_{m=1}^{j^*-1} (\min(c(b),\tau_m) - \tau_{m-1})_+$. Let $r^* = \min\{m : c(b) \le \tau_m\}$. Terms with $m < r^*$ equal $\tau_m - \tau_{m-1}$, term $m = r^*$ (if $r^* < j^*$) equals $c(b) - \tau_{r^*-1}$, and terms $m > r^*$ vanish; summing telescopes directly to $\min(c(b), \tau_{j^*-1})$. Setting $j^* = K+1$ yields $\sum_{m=1}^K v_m(b) = c(b)$.

\emph{Part (b).} Both algorithms exit warm-up in the identical HBM set $\{s_1, \dots, s_{k_1-1}, b_D\}$: inserting $b_D$ evicted the oldest slot $s_{k_1}$ (at credit $c_s$), draining $s_1, \dots, s_{k_1-1}$ to credit $0$, while $b_D$ sits at credit $M\tau_r$ (\textsc{Sym-Landlord}) or $\tau_r$ (\textsc{SplitTier-LL}) and is backed in Tier-2.
Under \textsc{SplitTier-LL}, during cycle~1 of $(s_{k_1}, s_1, \dots, s_{k_1-1})$, the first $k_1-1$ misses evict the $k_1-1$ zero-credit $s_j$'s (zero drain), leaving $\{b_D(\tau_r), s_{k_1}(c_s), \dots, s_{k_1-2}(c_s)\}$; the $k_1$-th miss ($s_{k_1-1}$) strictly evicts $b_D$ because $\tau_r < c_s$. The remaining $(q-1)k_1$ accesses in the round are all HBM hits (resetting all $s_j$ credits to $c_s$, with $s_{k_1}$ oldest after the final access $s_{k_1-1}$). At round end, $b_D$ misses HBM, hits Tier-2 at cost $\tau_r$, evicts the oldest block $s_{k_1}$ (credit $c_s$), and drains $s_1, \dots, s_{k_1-1}$ back to $0$---restoring the exact initial state! Every round therefore costs $k_1 c_s + \tau_r$.
Under \textsc{Sym-Landlord}, whenever a miss to $s_j$ triggers a positive credit drain (evicting some $s_i$ at credit $c_s$), the other $k_1 - 2$ shallow blocks in HBM have their credits reduced to $0$, so the next $k_1 - 2$ misses drain $0$ from $b_D$. Hence consecutive positive drains are separated by at least $k_1 - 1$ misses, bounding total positive drains across $qk_1$ cyclic misses by $\lceil qk_1 / (k_1 - 1) \rceil$. By hypothesis $\lceil qk_1/(k_1-1)\rceil c_s < M\tau_r$, so $b_D$ is never evicted, \textsc{Sym-Landlord} misses all $qk_1$ shallow accesses (cost $qk_1 c_s$), and then hits $b_D$ at round end (resetting $b_D$'s credit to $M\tau_r$). Dividing yields Eq.~\eqref{eq:thm2_sep}; for fixed $c_s/\tau_r$, $q = \Theta(\frac{k_1-1}{k_1} M)$, giving $\Omega(c_{\max}/\tau_r)$.
\end{proof}
\begin{remark}
Theorem~\ref{thm:telescope}(b) is established in the weighted single-object model; in prefix-tree workloads, accessing a deep block also touches its shallow ancestors, which we evaluate empirically across all four production traces in \S\ref{sec:eval_4trace}--\ref{sec:eval_3tier}.
\end{remark}

\subsection{Theorem 3: Zero-MSA Equivalence, Payback Thresholds, and Tier-2 Prefix-Closure Tradeoffs}
Compare three offline two-tier feasible sets under additive net cost: $\OPT_{\mathrm{PC,PC}}$ (prefix-closed HBM and prefix-closed Tier-2, with read-skipping permitted), $\OPT_{\mathrm{PC,ContigSplit}}$ (prefix-closed HBM + at most one contiguous Tier-2 read segment $[s_2, e_2)$ per request, \emph{zero MSA kernels}), and $\OPT_{\mathrm{GT,GT}}$ (unrestricted gap-tolerant HBM and Tier-2).

\begin{theorem}[Zero-MSA Equivalence, Write Payback, \& Tier-2 Prefix-Closure Tradeoffs]
\label{thm:contig}
Consider two disjoint chains $A, B$ of equal length $L$ starting from empty caches ($S_1(0) = S_2(0) = \emptyset$) with $c(i) = \alpha + \beta i$, read cost $\tau_r = \alpha + \beta d_r^*$ ($0 < d_r^* < L-1$), write cost $\tau_w \ge 0$, HBM capacity $k_1 = L$, and Tier-2 capacity $k_2 \le 2L$ across $R + 1$ alternating rounds $(A, B)^{R+1}$ (1 warm-up round + $R \ge 1$ subsequent rounds; all writes including warm-up-eviction writes are charged to additive net cost):
\begin{enumerate}[leftmargin=*,nosep]
  \item \textbf{Exact Zero-MSA Value Equivalence:} For \emph{all} $\tau_w \ge 0$ and $k_2 \le 2L$, under both Copy-Keep and Exclusive retention, $\OPT_{\mathrm{PC,ContigSplit}} = \OPT_{\mathrm{GT,GT}}$ identically (with zero shallow writes).
  \item \textbf{Write-Payback Condition for 100\% Deep Suffix Hits:} When $k_2 \ge 2(L - d_r^* - 1)$, there \emph{exists} an optimal schedule for both $\OPT_{\mathrm{PC,ContigSplit}}$ and $\OPT_{\mathrm{GT,GT}}$ achieving 100\% deep-suffix hits across all $R$ post-warmup rounds iff every depth $i > d_r^*$ satisfies $R(c(i)-\tau_r) \ge \tau_w$ (Copy-Keep, writing each block once on warm-up eviction) or $c(i) \ge \tau_r + \tau_w$ (Exclusive). Every optimal schedule achieves 100\% deep-suffix hits (strict payback) iff the corresponding inequality is strict ($>$). (At equality, e.g.\ $L=3, \alpha=\beta=1, \tau_r=2, \tau_w=1, k_2=2, R=1$, zero-write recomputation and 100\%-deep-hit offloading tie at cost $24$; above threshold, e.g.\ $\tau_w=10$, zero writes is uniquely optimal.)
  \item \textbf{Tier-2 Prefix-Closure Starvation \& Partial-Prefix Tradeoff:}
  \begin{itemize}[leftmargin=*,nosep]
    \item \emph{Strict Starvation ($k_2 \le d_r^* + 1$):} A prefix-closed Tier-2 cannot store any block with $c(i) > \tau_r$, so $\OPT_{\mathrm{PC,PC}}$ achieves zero strictly profitable Tier-2 reads ($\OPT_{\mathrm{PC,PC}} = \OPT_{\mathrm{No\text{-}T2}}$).
    \item \emph{Static Allocation vs.\ Dynamic Switching ($d_r^*+1 < k_2 < 2L$):} Any static zero-rewrite $\OPT_{\mathrm{PC,PC}}$ allocation chooses prefix lengths $n_A + n_B \le k_2$ (potentially asymmetric, e.g.\ $n_A=L, n_B=0$ when $k_2 \ge L$), necessarily leaving $(L-n_A) + (L-n_B) \ge 2L - k_2$ deepest tail blocks uncached across the two chains. Conversely, any $\OPT_{\mathrm{PC,PC}}$ schedule hitting the deepest block ($d=L-1$) of \emph{both} chains on every post-warmup round requires $L \le k_2 < 2L$ and must perform at least $2L - k_2$ Tier-2 writes across each of the $2R - 1$ consecutive deep-hit transitions between $A$ and $B$---incurring at least $(2R - 1)(2L - k_2)$ Tier-2 writes within the $R$ post-warmup rounds, and (including at least $L$ initial writes prior to the first deep hit) at least $L + (2R - 1)(2L - k_2) \ge 2R(2L - k_2)$ cumulative Tier-2 writes from cold start.
  \end{itemize}
\end{enumerate}
\end{theorem}

\begin{proof}
\emph{(1)} Since $k_1 = L$ and $A \cap B = \emptyset$, serving $B$ evicts all of $A$ from HBM (and vice versa), yielding zero HBM hits in all three architectures and guaranteeing that all $L$ blocks of the just-served chain $X \in \{A, B\}$ reside in HBM immediately prior to its eviction. Take any optimal $\OPT_{\mathrm{GT,GT}}$ schedule $(S_A(t), S_B(t))$ in Tier-2 (by Lemma~\ref{lem:zero_shallow}, containing only depths $i > d_r^*$), and let $n_X(t) = |S_X(t)|$ be the cardinality of chain $X$'s Tier-2 set after step $t$. Define the nested suffix-compressed schedule $S'_X(t) = [L - n_X(t), L)$ (of identical cardinality $n_X(t)$, preserving $n_A(t) + n_B(t) \le k_2$). Because $c(i) - \tau_r = \beta(i - d_r^*)$ is strictly increasing in $i$, reading $S'_X(t-1)$ achieves at least the read savings of $S_X(t-1)$ at every step $t$. Across consecutive steps, nestedness gives $|S'_X(t) \setminus S'_X(t-1)| = [n_X(t) - n_X(t-1)]_+ \le |S_X(t) \setminus S_X(t-1)|$, so total Tier-2 writes never increase. Moreover, in the original schedule $n_X(t) > n_X(t-1)$ can occur only when at least one block of $X$ is legally written to Tier-2 from HBM (i.e.\ at an eviction of $X$, when all $L$ blocks of $X$ are simultaneously in HBM), so every block in $S'_X(t) \setminus S'_X(t-1)$ is legally available to write. Under Exclusive retention, reading $S'_X(t-1)$ removes all $n_X(t-1)$ blocks, so subsequent re-insertion counts match identically. Since $S'_X(t)$ is a single contiguous deep suffix per chain, it is feasible for $\OPT_{\mathrm{PC,ContigSplit}}$, proving $\OPT_{\mathrm{PC,ContigSplit}} = \OPT_{\mathrm{GT,GT}}$.
\emph{(2)} With $k_2 \ge 2(L-d_r^*-1)$, each depth $i > d_r^*$ is decoupled across the $R+1$ rounds from cold start: under Copy-Keep, writing depth $i$ once upon warm-up eviction (cost $\tau_w$) and reading it $R$ times saves $R(c(i)-\tau_r) - \tau_w$ (non-negative iff $\ge$, strictly positive iff $>$); under Exclusive, each post-warmup read requires a paired write, netting $c(i) - \tau_r - \tau_w$ per round.
\emph{(3)} Any prefix-closed Tier-2 holding depth $i \ge d_r^*+1$ must store all $i+1 \ge d_r^*+2$ ancestors; thus $k_2 \le d_r^*+1$ admits no profitable block. For $d_r^*+1 < k_2 < 2L$, any static prefix-closed state holds $[0, n_A)$ and $[0, n_B)$ with $n_A + n_B \le k_2$, leaving $(L-n_A)+(L-n_B) \ge 2L-k_2$ deepest blocks uncached. To hit depth $L-1$ of chain $A$ in a prefix-closed Tier-2, all $L$ blocks of $A$ must be resident (requiring $k_2 \ge L$ and at least $L$ initial Tier-2 writes prior to the first deep hit), leaving at most $k_2 - L$ slots for $B$; thus each of the $2R - 1$ consecutive deep-hit transitions between $A$ and $B$ across the $2R$ post-warmup requests requires writing at least $L - (k_2 - L) = 2L - k_2$ missing blocks. Summing gives $\ge (2R - 1)(2L - k_2)$ Tier-2 writes within the $R$ post-warmup rounds and $\ge L + (2R - 1)(2L - k_2) \ge 2R(2L - k_2)$ cumulative Tier-2 writes from cold start (e.g., at $L=k_2=3, R=1$, writing $A$ during warm-up and $B$ on the first measured request uses $3$ in-window writes and $6$ cumulative writes, with zero blocks written twice).
\end{proof}

\subsection{Theorem 4: Parallel Compute--I/O Overlap Minimax Law}
\begin{theorem}[Exact Discrete Parallel Minimax Law]
\label{thm:overlap}
For a length-$L$ request with HBM prefix hit $[0, h)$ ($0 \le h < L$) and Tier-2 contiguous suffix $[d, L)$ ($h \le d \le L$), let $T_{\mathrm{comp}}(h, d) = \sum_{i=h}^{d-1}(\alpha + \beta i)$ and $T_{\mathrm{io}}(d, L) = (L-d)\tau_r$. Then $T_{\mathrm{par}}(d) = \max(T_{\mathrm{comp}}(h, d), T_{\mathrm{io}}(d, L))$ is unimodal in $d$, and its exact integer optimum is
\begin{equation}
  d_{\mathrm{int}}^* = \arg\min_{d \in \{\lfloor d_{\mathrm{ovl}}^* \rfloor,\; \lceil d_{\mathrm{ovl}}^* \rceil\}} T_{\mathrm{par}}(d),
  \label{eq:thm4_int}
\end{equation}
where $d_{\mathrm{ovl}}^* \in [h, L]$ is the unique positive continuous root of
\begin{equation}
  \tfrac{1}{2}\beta d^2 + \bigl(\alpha - \tfrac{1}{2}\beta + \tau_r\bigr)d - \bigl(L\tau_r + T_{\mathrm{comp}}(0, h)\bigr) = 0.
  \label{eq:thm4_root}
\end{equation}
Whenever $c(h) < (L-h)\tau_r$ and $\tau_r < T_{\mathrm{comp}}(h, L)$, $T_{\mathrm{par}}(d_{\mathrm{int}}^*) < \min(T_{\mathrm{comp}}(h, L), T_{\mathrm{io}}(h, L))$---even when $d_r^* \ge L$.
\end{theorem}
\begin{proof}
$T_{\mathrm{comp}}(h, d)$ is strictly increasing and $T_{\mathrm{io}}(d, L)$ is strictly decreasing in $d \in [h, L]$, crossing uniquely at $d_{\mathrm{ovl}}^*$. Thus $T_{\mathrm{par}}(d)$ decreases for $d \le \lfloor d_{\mathrm{ovl}}^* \rfloor$ and increases for $d \ge \lceil d_{\mathrm{ovl}}^* \rceil$, so its discrete minimum is attained at one of $\{\lfloor d_{\mathrm{ovl}}^* \rfloor, \lceil d_{\mathrm{ovl}}^* \rceil\}$ (note that naive rounding can fail when $\beta \gg \alpha$, e.g.\ $h=0, L=2, \alpha=1, \beta=16, \tau_r=16$ has $d_{\mathrm{ovl}}^* \approx 1.515$ yet $T_{\mathrm{par}}(1)=16 < T_{\mathrm{par}}(2)=18$). Strict dominance follows directly from evaluating $d=h+1$ and $d=L-1$.
\end{proof}

\subsection{Theorem 5: Abstract $K$-Tier Demand-Paging Bounds and Ski-Rental Write Admission}
Consider the \textbf{abstract single-object HBM-inserting demand-paging model} with $K$ physical cache tiers ($m \in \{1, \dots, K\}$), additive read costs, and \textsc{Virtual-Telescope-LL}: $K$ independent virtual Landlord projections, where projection $m$ maintains capacity $k_m$ under weight $v_m(b) = (\min(c(b),\tau_m) - \tau_{m-1})_+$ and runs exclusively on the positive-weight subsequence $\sigma_m = \{t : v_m(b_t) > 0\}$.

\begin{theorem}[Abstract $K$-Tier HBM-Inserting Demand-Paging \& Isolated Ski-Rental Bounds]
\label{thm:online}
Let $\OPT_{\mathrm{HBM\text{-}ins}}^{(K)}$ denote any offline single-object $K$-tier demand-paging schedule with physical capacities $h_1, \dots, h_K$ that \emph{inserts every served object $b_t$ into Tier~1 (HBM)} after service ($b_t \in O_1(t)$, matching LLM serving where active KV blocks reside in HBM during execution), and let $H_m = \sum_{j=1}^m h_j$. Suppose \textsc{Virtual-Telescope-LL} has capacities $k_m \ge H_m$ for all $m \in \{1, \dots, K\}$.
\begin{enumerate}[leftmargin=*,nosep]
  \item \textbf{Zero-Write-Cost Latency Bound ($\tau_{w,m} = 0$):} For any single-object sequence $\sigma$,
  \begin{equation}
  \begin{aligned}
    &\mathrm{Lat}(\textsc{Virtual-Telescope-LL}, \sigma) \\
    &\quad \le \max_{1 \le m \le K} \frac{k_m}{k_m - H_m + 1}\cdot \OPT_{\mathrm{HBM\text{-}ins}}^{(K)}(\sigma) + C_{\mathrm{init}}.
  \end{aligned}
    \label{eq:thm5_lat}
  \end{equation}
  \item \textbf{Ski-Rental Write Gate ($\tau_{w,m} > 0$):} Augmenting virtual projection $m \ge 2$ with a Ski-Rental accumulator ($a_m(b) \leftarrow a_m(b) + v_m(b)$ on virtual misses $b \notin S_m$; write $b$ to $S_m$ once $a_m(b) \ge \tau_{w,m}$ and reset $a_m(b) = 0$) ensures total Tier-$m$ write cost never exceeds the virtual Tier-$m$ miss rent $\sum_t v_m(b_t)\mathbf{1}[b_t \notin S_m(t-1)]$. Moreover, for an isolated block ($0 < v < w$) with no subsequent Tier-$m$ eviction accessed $m_b \ge 1$ times, letting $r = \lceil w/v \rceil$, Ski-Rental incurs $m_b v$ if $m_b < r$ and $rv + w$ if $m_b \ge r$, which is strictly $\le 2 \min(m_b v, v + w) = 2\cdot\OPT$ for all $v, w > 0$ and $m_b \ge 1$ (whereas always-write suffers $\Omega(w/v)$ at $m_b=1$ and a static gate $v > w$ suffers $\Omega(m_b)$).
\end{enumerate}
\end{theorem}

\begin{proof}
\emph{Part (1).} For any feasible HBM-inserting offline schedule $(O_1(t), \dots, O_K(t))$ with $|O_j(t)| \le h_j$ and $b_t \in O_1(t)$, define nested unions $U_m(t) = \bigcup_{j=1}^m O_j(t)$ ($|U_m(t)| \le H_m$). Because $O_1(t)$ inserts $b_t$ and lower tiers admit only $b_t$ or demotions from upper tiers, every $U_m(t)$ satisfies \emph{both} $U_m(t) \subseteq U_m(t-1) \cup \{b_t\}$ and mandatory post-service residency $b_t \in U_m(t)$. By Theorem~\ref{thm:telescope}(a), $\OPT_{\mathrm{HBM\text{-}ins}}^{(K)}(\sigma) = \sum_{m=1}^K \sum_{t \in \sigma_m} v_m(b_t)\mathbf{1}[b_t \notin U_m(t-1)]$. Restricting $U_m$ to the positive-weight subsequence $\sigma_m = \{t : v_m(b_t) > 0\}$ (deleting zero-weight requests, which contribute zero cost and can only leave extra items evicted without increasing misses on $\sigma_m$) yields a valid single-tier mandatory-insert demand-paging schedule of capacity $H_m$ on $\sigma_m$, so $\sum_{t \in \sigma_m} v_m(b_t)\mathbf{1}[b_t \notin U_m(t-1)] \ge \OPT_{1\text{-tier}}(H_m, v_m, \sigma_m)$. For \textsc{Virtual-Telescope-LL}, actual latency is $\sum_{m=1}^K \sum_{t \in \sigma_m} v_m(b_t)\mathbf{1}[b_t \notin \bigcup_{j=1}^m S_j(t-1)] \le \sum_{m=1}^K \sum_{t \in \sigma_m} v_m(b_t)\mathbf{1}[b_t \notin S_m(t-1)]$. Applying Young's single-tier Landlord bound~\cite{young1994landlord} independently to each projection $m$ on $\sigma_m$ with capacity $k_m \ge H_m$ and summing over $m = 1 \dots K$ yields Eq.~\eqref{eq:thm5_lat}.

\emph{Part (2).} Each write $\tau_{w,m}$ is charged to the $\ge \tau_{w,m}$ of virtual Tier-$m$ miss rent accumulated in $a_m(b)$ since $b$'s previous eviction, so $\sum \tau_{w,m} W_m \le \sum_t v_m(b_t)\mathbf{1}[b_t \notin S_m(t-1)]$. For an isolated block with $r = \lceil w/v \rceil \ge 2$: if $m_b < r$, $m_b v < w < v+w$ so Ski-Rental equals $\OPT$; if $m_b \ge r$, note $(r-1)v < w \implies rv < v+w$, hence $rv + w < (v+w) + w < 2(v+w)$, and simultaneously $m_b \ge r \implies m_b v \ge rv \ge w \implies rv + w \le 2rv \le 2m_b v$. Thus $rv + w \le 2\min(m_b v, v+w) = 2\cdot\OPT$ (holding even when $w/v$ is non-integer, e.g.\ $v=0.6, w=1 \implies rv+w = 2.2 \le 2 \cdot 1.2 = 2.4$ at $m_b=2$).
\end{proof}
\begin{remark}
The HBM-inserting premise ($b_t \in O_1(t)$) in Theorem~\ref{thm:online}(1) is strictly necessary: if an offline comparator may bypass HBM and place a served object directly into a slower tier, then on $K=2, h_1=h_2=1, k_1=1, k_2=2, \tau_1=10, c(D)=20, c(S)=1$ with sequence $(D,S)^n$, bypassing HBM for $S$ costs $20 + n$, whereas \textsc{Virtual-Telescope-LL} incurs $20 + n + 10(n-1)$ (ratio $\to 11 > 2$, confirmed in \texttt{src/verify\_theorems.cpp}). Furthermore, Theorem~\ref{thm:online} applies to abstract single-object virtual projections; our production-trace policies (\S\ref{sec:arch}) operate on pinned prefix-tree paths with eviction-time Tier-2 updates and sampled Landlord, and are evaluated as practical online instantiations motivated by Theorems~\ref{thm:telescope}--\ref{thm:online}.
\end{remark}

\section{The \textsc{ContigSplit} Architecture}
\label{sec:arch}
\paragraph{Zero-MSA Execution via Prefix-Closed HBM + Contiguous Deep Segments.}
Single-tier gap-tolerant caching~\cite{zhang2026convexity} needed custom non-contiguous attention kernels (MSA). \textsc{ContigSplit} eliminates MSA in multi-tier engines:
\begin{enumerate}[leftmargin=*,nosep]
  \item \textbf{HBM (Tier 1)} runs a 100\% stock prefix-closed Radix tree (exact leaf-only eviction). Every request $r_t$ hits a contiguous HBM prefix $[0, h_1)$. Leaf-only HBM eviction \emph{naturally evicts deep leaves first}---spilling the highest-$v_2$ blocks into Tier-2 while retaining shared shallow roots in HBM.
  \item \textbf{Tier-2 (RDMA / NVMe)} stores KV tensors in \textbf{token-major layout} $[L, n_{\mathrm{layers}}, 2, n_{\mathrm{kv\_heads}}, d_{\mathrm{head}}]$. Our pre-packed physical prototype (\S\ref{sec:eval_hw}) measures single-file contiguous byte ranges for any suffix $[s_2, e_2)$ without random seeks, while our online trace benchmarks (\S\ref{sec:eval_4trace}--\ref{sec:eval_3tier}) validate logical block contiguity.
  \item \textbf{Additive Segment Selection \& Parallel Causal Stitch:} On arrival, \textsc{ContigSplit} scans $[h_1, L)$ in $O(L)$ time to choose the contiguous Tier-2-resident segment $[s_2, e_2)$ maximizing additive net savings $\sum_{i=s_2}^{e_2-1}(c(i)-\tau_r)$. (We explicitly note that this fast online rule optimizes additive compute+I/O savings rather than solving Theorem~\ref{thm:overlap}'s per-request minimax problem.) CUDA stream~0 recomputes $[h_1, s_2)$ while an I/O worker + CUDA stream~1 loads $[s_2, e_2)$ from Tier-2. Concatenating $[0, h_1)\Vert [h_1, s_2)\Vert [s_2, e_2)$ yields a 100\% contiguous causal KV cache for stock FlashAttention/SDPA to compute trailing turn tokens $[e_2, L)$.
\end{enumerate}

\paragraph{Practical Online Instantiations (Algorithm~\ref{alg:contigsplit}).}
We evaluate three zero-MSA eviction-time heuristics alongside gap-tolerant baselines:
\begin{itemize}[leftmargin=*,nosep]
  \item \textbf{\textsc{ContigSplit-LRU}:} Zero-hyperparameter heuristic using Radix-LRU in HBM, LRU in Tier-2, and depth gate $c(d) > \tau_r + \tau_w$.
  \item \textbf{\textsc{ContigSplit-SR-LL} (Eviction-Time SR Heuristic):} Uses Telescoping weights $v_1(b) = \min(c(b), \tau_r)$ (when backed) in HBM, $v_2(b) = (c(b)-\tau_r)_+$ in Tier-2, and an eviction-time ghost accumulator $a(b) \ge \lambda_w \tau_w$.
  \item \textbf{\textsc{ContigSplit-APL} (Reuse-Probability Heuristic):} Uses a bounded ghost table to estimate reuse probabilities $(\hat{p}_{\mathrm{new}}, \hat{p}_{\mathrm{ver}})$~\cite{zhang2026convexity} and gates writes by $\hat{p}(b)\cdot (c(b) - \tau_r) > \lambda_w \tau_w$.
\end{itemize}

\begin{algorithm}[t]
\caption{\textsc{ContigSplit} Serving \& Offload Path (Zero-MSA)}
\label{alg:contigsplit}
\footnotesize
\begin{algorithmic}[1]
\REQUIRE Request $r_t = (b_0, \dots, b_{L-1})$, prefix-closed HBM $S_1$, Copy-Keep Tier-2 $S_2$, read/write costs $(\tau_r, \tau_w)$
\STATE Match longest contiguous HBM prefix $[0, h_1)$ in $S_1$; pin $[0, h_1)$
\STATE Select contiguous segment $[s_2, e_2) \subseteq [h_1, L)$ resident in $S_2$ maximizing $\sum_{i=s_2}^{e_2-1}(c(i)-\tau_r)$; record \texttt{hit2\_flag}
\IF{$s_2 < e_2$}
  \STATE \textbf{parallel:} GPU recomputes $[h_1, s_2)$ \textbf{$\Vert$} I/O worker reads $[s_2, e_2)$ from $S_2$
  \STATE Stitch contiguous KV $[0, h_1) \Vert [h_1, s_2) \Vert [s_2, e_2)$; touch $[s_2, e_2)$ in $S_2$ (Copy-Keep)
  \STATE GPU computes trailing turn $[e_2, L)$ via stock causal attention
\ELSE
  \STATE GPU computes $[h_1, L)$ via stock causal attention
\ENDIF
\STATE Evict needed Radix leaves $\mathcal{E}_1$ from $S_1$ (LRU or Telescoping credit $v_1$)
\FOR{each evicted block $e \in \mathcal{E}_1$}
  \IF{$e \in S_2$}
    \STATE Touch $e$ in $S_2$ \COMMENT{Copy-Keep: 0 logical SSD writes}
  \ELSIF{WriteGate$(e, c(e)-\tau_r, \tau_w)$ passes}
    \STATE Evict min-$v_2$ block from $S_2$ if full; write $e$ to $S_2$
  \ENDIF
\ENDFOR
\STATE Insert $[h_1, L)$ root-to-leaf into $S_1$ using true \texttt{hit2\_flag} snapshot
\end{algorithmic}
\end{algorithm}

\section{Evaluation}
\label{sec:eval}
We evaluate across five layers: (1)~numerical instance/boundary checkers and exact HiGHS 2-tier MILP (\S\ref{sec:eval_milp}); (2)~four production traces totaling 1.26B blocks on 2-tier RDMA/NVMe (\S\ref{sec:eval_4trace}); (3)~gap-tolerant 3-tier HBM+RDMA+NVMe and write--latency sweeps (\S\ref{sec:eval_3tier}); (4)~physical RTX~5060 + Samsung NVMe SSD measurements on \texttt{Qwen2.5-7B-Instruct} plus H100/B200 roofline analysis (\S\ref{sec:eval_hw}); and (5)~1,400 event-accurate True-CRN two-resource closed-loop runs including a paired serial overlap ablation (\S\ref{sec:eval_crn}).

\subsection{Numerical Instance Checks and Exact HiGHS 2-Tier MILP}
\label{sec:eval_milp}
\begin{figure*}[t]
  \centering
  \includegraphics[width=0.95\textwidth]{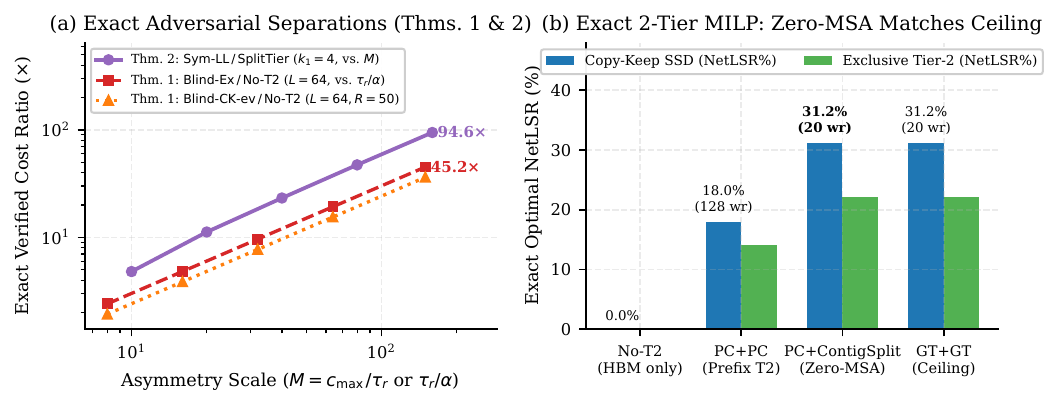}
  \caption{(a) Exact verified adversarial ratios parsed directly from \texttt{results/theorems\_verified.txt} for Theorem~\ref{thm:blind} ($L=64, R=50, \tau_r \in [80, 1500]$: finite-$R$ eviction-time Copy-Keep up to $36.2\times$ and Exclusive up to $45.2\times$) and Theorem~\ref{thm:telescope} ($k_1=4$, up to $94.6\times$). (b) Exact HiGHS 2-tier additive-cost MILP ($0.0\%$ MIP gap): zero-MSA $\OPT_{\mathrm{PC,ContigSplit}}$ identically matches $\OPT_{\mathrm{GT,GT}}$ on the 2-chain instance while cutting Copy-Keep writes by $84.4\%$ vs.\ $\OPT_{\mathrm{PC,PC}}$.}
  \label{fig:theory}
\end{figure*}

Our standalone deterministic checker (\texttt{src/verify\_theorems.cpp}, exact min-credit Landlord, zero sampling) numerically checks representative adversarial instances and tight boundary cases against our closed-form formulas ($<10^{-9}$ error):
\begin{itemize}[leftmargin=*,nosep]
  \item \textbf{Theorem~\ref{thm:blind} (State-Machine Check):} Simulating actual HBM + Tier-2 state for $\alpha=10, \beta=1, L=64, R=50$ ($\bar{c}=41.5, c_{\max}=73$) across $\tau_r \in [80, 1500]$ (strictly satisfying $\tau_r > c_{\max}$, with $\tau_w = 0.25\tau_r$) matches Eq.~\eqref{eq:thm1_ck} (eviction-time Copy-Keep: $1.933\times$--$36.235\times$), pre-populated Copy-Keep ($1.928\times$--$36.145\times$), and Exclusive Eq.~\eqref{eq:thm1_ex} ($2.410\times$--$45.181\times$) to $10^{-12}$ (Fig.~\ref{fig:theory}a).
  \item \textbf{Theorem~\ref{thm:telescope}(b):} Across $k_1 \in \{2, 3, 4, 8\}$ and $M \in [3.1, 160]$ satisfying $M\tau_r > 2c_s$, exact Landlord ratios ($2.68\times$ at $k_1{=}2, M{=}10$; $4.81\times$--$94.59\times$ at $k_1{=}4$; $30.26\times$ at $k_1{=}8, M{=}40$) match Eq.~\eqref{eq:thm2_sep} to $10^{-9}$ (Fig.~\ref{fig:theory}a), while the boundary check at $k_1=3, \tau_r=2, c_s=3$ confirms $M=2.5$ gives $q=0$ and $M=3.1$ gives $q=1$.
  \item \textbf{Theorems~\ref{thm:contig}, \ref{thm:overlap}, \& \ref{thm:online} Boundaries:} The checker verifies Theorem~\ref{thm:contig}'s tie ($L=3, \tau_w=1, R=1$, cost $24$), asymmetric static-pinning ($L=4, k_2=4, \tau_w=2, R=10$: $198$ vs.\ $168$), and finite-$R$ write-bound ($L=k_2=3, R=1$: $3$ in-window writes, $6$ cumulative writes, cost $22.6$) boundaries; Theorem~\ref{thm:overlap}'s asymmetric rounding edge case ($h=0, L=2, \alpha=1, \beta=16, \tau_r=16 \implies d_{\mathrm{int}}^*=1, T_{\mathrm{par}}=16<18$); Theorem~\ref{thm:online}(1)'s HBM-bypass counterexample ($10.05\times \to 11\times$) alongside a 200-step exact-DP HBM-inserting check ($0.445\times \le 1.333\times$); and Theorem~\ref{thm:online}(2)'s non-divisible Ski-Rental check ($v=0.6, w=1.0 \implies 1.8333 \le 2.0$).
\end{itemize}

Table~\ref{tab:milp} and Fig.~\ref{fig:theory}b report exact global optima solved to $0.0\%$ MIP gap via HiGHS~\cite{huangfu2018highs} (\texttt{scripts/exact\_2tier\_milp\_v2.py}). We emphasize the exact MILP scope: the solver minimizes \emph{additive net cost} (recompute + read + write; not parallel $\max$ TTFT) over three offline feasible sets, enforcing single-contiguous-segment reads per request ($\sum_i z_{t,i} \le 1$) for $\OPT_{\mathrm{PC,ContigSplit}}$ (without constraining physical layout) and permitting $\OPT_{\mathrm{PC,PC}}$ to skip unprofitable shallow reads (unlike online \textsc{Blind-PC+PC}). On the Theorem~\ref{thm:contig} 2-chain instance ($L=16$, $6$ total rounds: $1$ warm-up + $R=5$ post-warmup, $k_1=16, k_2=20, \tau_r=6, \tau_w=2$), $\OPT_{\mathrm{PC,ContigSplit}}$ matches $\OPT_{\mathrm{GT,GT}}$ identically under Copy-Keep ($1122.0$, $31.25\%$ $\NetLSR$, $-84.4\%$ writes vs.\ $\OPT_{\mathrm{PC,PC}}$) and Exclusive ($1272.0$, $22.06\%$). On a dense 45-request slice ($L_{\max}=24$) from real Mooncake-Tool, $\OPT_{\mathrm{PC,ContigSplit}}$ ($5557.0$, $4$ writes, $0$ shallow) improves over $\OPT_{\mathrm{PC,PC}}$ ($5581.0$, $12$ writes, $8$ shallow) while leaving a $70$-unit ($1.12\text{ pp}$) gap to $\OPT_{\mathrm{GT,GT}}$ ($5487.0$).

\begin{table}[t]
\centering
\caption{Exact 2-Tier Additive-Cost Offline MILP (HiGHS, $0.0\%$ MIP gap) comparing offline feasible sets ($\OPT_{\mathrm{PC,PC}}$ allows read-skipping; $\OPT_{\mathrm{PC,ContigSplit}}$ enforces prefix-closed HBM + single contiguous Tier-2 read segment per request).}
\label{tab:milp}
\resizebox{\columnwidth}{!}{%
\begin{tabular}{llrrrrr}
\toprule
Instance & Offline Model & NetCost & NetLSR\% & T2Wr & ShalWr & H2Hit \\
\midrule
Thm.~3 2-Chain & $\OPT_{\mathrm{No\text{-}T2}}$ & 1632.0 & 0.00 & 0 & 0 & 0 \\
(Copy-Keep, & $\OPT_{\mathrm{PC,PC}}$ & 1338.0 & 18.02 & 128 & 28 & 100 \\
$k_1{=}16, k_2{=}20$) & \textbf{$\OPT_{\mathrm{PC,ContigSplit}}$} & \textbf{1122.0} & \textbf{31.25} & \textbf{20} & \textbf{0} & \textbf{100} \\
 & $\OPT_{\mathrm{GT,GT}}$ (Offline) & 1122.0 & 31.25 & 20 & 0 & 100 \\
\midrule
Thm.~3 2-Chain & $\OPT_{\mathrm{PC,PC}}$ & 1402.0 & 14.09 & 160 & 60 & 100 \\
(Exclusive) & \textbf{$\OPT_{\mathrm{PC,ContigSplit}}$} & \textbf{1272.0} & \textbf{22.06} & \textbf{80} & \textbf{0} & \textbf{80} \\
 & $\OPT_{\mathrm{GT,GT}}$ (Offline) & 1272.0 & 22.06 & 80 & 0 & 80 \\
\midrule
Mooncake-Tool & $\OPT_{\mathrm{No\text{-}T2}}$ & 5585.0 & 10.87 & 0 & 0 & 0 \\
Long Slice & $\OPT_{\mathrm{PC,PC}}$ & 5581.0 & 10.93 & 12 & 8 & 16 \\
(Copy-Keep, & \textbf{$\OPT_{\mathrm{PC,ContigSplit}}$} & \textbf{5557.0} & \textbf{11.31} & \textbf{4} & \textbf{0} & \textbf{16} \\
$L_{\max}{=}24$) & $\OPT_{\mathrm{GT,GT}}$ (Offline) & 5487.0 & 12.43 & 1 & 0 & 3 \\
\bottomrule
\end{tabular}}
\end{table}

\subsection{Production 4-Trace Benchmark (1.26B Blocks, 2-Tier)}
\label{sec:eval_4trace}
\begin{figure*}[t]
  \centering
  \includegraphics[width=0.96\textwidth]{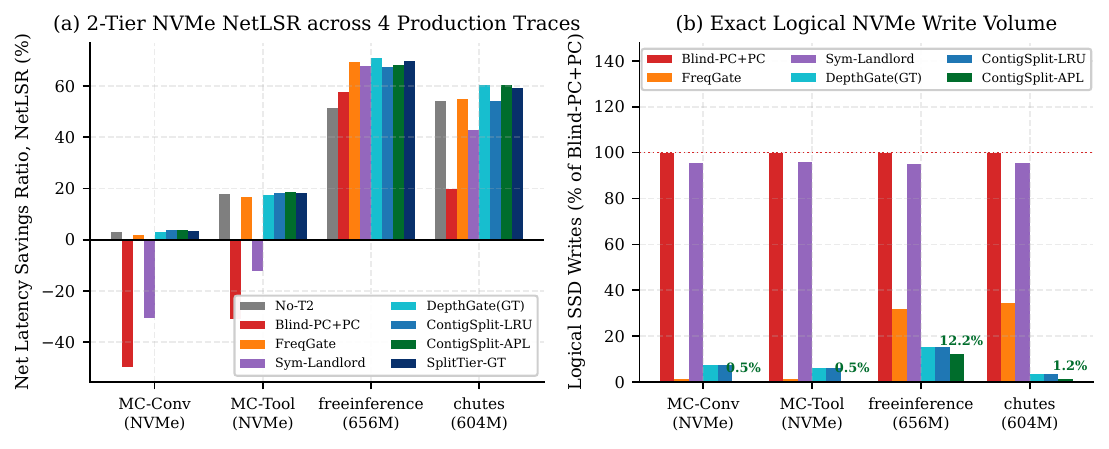}
  \caption{2-Tier Copy-Keep NVMe across all 4 production traces (1.26B blocks), including gap-tolerant \textsc{DepthGate-LRU}. (a) \textsc{Blind-PC+PC} suffers severe negative or degraded $\NetLSR$, whereas zero-MSA \textsc{ContigSplit-APL} gains $+10.35$ to $+53.49\text{ pp}$. (b) Exact logical NVMe write volume (from integer block counts: $0.47\%$, $0.52\%$, $12.2\%$, $1.21\%$ of \textsc{Blind-PC+PC}).}
  \label{fig:4trace}
\end{figure*}

We evaluate 11 policies on four real production traces (\texttt{src/multitier\_benchmark.cpp}, $S=64$-sampled Landlord, Copy-Keep semantics, exact integer write counters, cleanly separating service-time \texttt{hit2\_flag} snapshots from post-update Tier-2 backing state; Mooncake Exclusive runs use leaf-to-root removal, retaining shared branching ancestors in Tier-2 only under prefix-closed \textsc{Blind-PC+PC} while sibling subtrees persist): \textsc{Mooncake-Conv} and \textsc{Mooncake-Tool}~\cite{qin2025mooncake} ($C_1=2048, C_2=16384, \alpha=10, \beta=1$; RDMA $\tau_r=40, \tau_w=10$; NVMe $\tau_r=80, \tau_w=20$), and \textsc{freeinference} (656M blocks) and \textsc{chutes} (604M blocks) calibrated to RTX~5060 16-token block parameters ($C_1=16384, C_2=65536, \alpha=865, \beta=2$; RDMA $\tau_r \in \{4000, 2000\}$; NVMe $\tau_r=8000, \tau_w=2000$). Table~\ref{tab:4trace} and Fig.~\ref{fig:4trace} include \textbf{\textsc{DepthGate-LRU}} (gap-tolerant HBM+Tier-2) alongside all zero-MSA \textsc{ContigSplit} variants and gap-tolerant \textsc{SplitTier-GT-APL} (an online heuristic, distinct from offline $\OPT_{\mathrm{GT,GT}}$). All write reductions are reported as \emph{logical block write volume} (physical flash endurance depends additionally on SSD FTL write amplification).

\begin{table*}[t]
\centering
\caption{2-Tier Copy-Keep NVMe evaluation across all four production traces (1.26B blocks total). \textsc{ContigSplit-*} are 100\% zero-MSA (prefix-closed HBM + single contiguous Tier-2 segment maximizing additive savings, evaluated under Eq.~\eqref{eq:causal_ovl}). Logical write counts (\texttt{T2Wr}) report exact integer totals (K/M blocks). \textsc{Sym-Landlord} is the uncapped two-tier extension of~\cite{zhang2026convexity}.}
\label{tab:4trace}
\resizebox{\textwidth}{!}{%
\begin{tabular}{llccccrrr}
\toprule
Trace (NVMe, Copy-Keep) & Policy & Zero-MSA & LSR\% & \textbf{NetLSR\%} & OvlLSR\% & \textbf{Logical T2Wr} & TurnP99 & \textbf{OvlP99} \\
\midrule
\textsc{Mooncake-Conv} & \textsc{No-T2 (Radix-LRU)} & \checkmark & 2.97 & 2.97 & 2.97 & 0 & 14,850 & 14,850 \\
($C_1{=}2\text{K}, C_2{=}16\text{K}$) & \textsc{Blind-PC+PC} (Uniform) & \checkmark & $-11.75$ & $-49.52$ & $-11.75$ & 225,398 & 14,310 & 14,310 \\
 & \textsc{FreqGate-LRU} & $\times$ & 2.29 & 1.87 & 2.63 & 2,546 & 15,521 & 15,521 \\
 & \textsc{Sym-Landlord} (Uncapped) & $\times$ & 5.62 & $-30.37$ & 9.40 & 214,844 & 13,474 & 12,191 \\
 & \textsc{DepthGate-LRU} (GT) & $\times$ & 5.77 & 3.01 & \textbf{9.70} & 16,460 & 13,475 & \textbf{11,726} \\
 & \textbf{\textsc{ContigSplit-LRU}} & \checkmark & \textbf{6.52} & 3.76 & 9.52 & 16,439 ($-92.7\%$) & \textbf{12,506} & \textbf{11,726} \\
 & \textbf{\textsc{ContigSplit-SR-LL}} & \checkmark & 5.85 & 2.92 & 9.64 & 17,526 ($-92.2\%$) & 13,355 & 12,035 \\
 & \textbf{\textsc{ContigSplit-APL}} & \checkmark & 4.14 & \textbf{3.97} & 4.80 & \textbf{1,067 ($-99.5\%$)} & 14,460 & 14,310 \\
 & \textsc{SplitTier-GT-APL} (GT Online) & $\times$ & 3.66 & 3.48 & 4.39 & 1,080 & 14,460 & 14,310 \\
\midrule
\textsc{Mooncake-Tool} & \textsc{No-T2 (Radix-LRU)} & \checkmark & 17.87 & 17.87 & 17.87 & 0 & 8,073 & 8,073 \\
($C_1{=}2\text{K}, C_2{=}16\text{K}$) & \textsc{Blind-PC+PC} (Uniform) & \checkmark & 2.85 & $-30.78$ & 2.85 & 216,705 & 8,465 & 8,465 \\
 & \textsc{FreqGate-LRU} & $\times$ & 16.95 & 16.54 & 17.26 & 2,627 & 8,201 & 8,073 \\
 & \textsc{Sym-Landlord} (Uncapped) & $\times$ & 19.93 & $-12.29$ & \textbf{23.29} & 207,689 & 7,695 & 6,320 \\
 & \textsc{DepthGate-LRU} (GT) & $\times$ & 19.60 & 17.47 & 22.82 & 13,737 & 7,820 & \textbf{6,050} \\
 & \textbf{\textsc{ContigSplit-LRU}} & \checkmark & \textbf{20.53} & 18.40 & 22.82 & 13,754 ($-93.7\%$) & \textbf{7,326} & \textbf{6,050} \\
 & \textbf{\textsc{ContigSplit-SR-LL}} & \checkmark & 19.85 & 17.57 & 22.94 & 14,734 ($-93.2\%$) & 7,695 & 6,161 \\
 & \textbf{\textsc{ContigSplit-APL}} & \checkmark & 18.90 & \textbf{18.72} & 19.53 & \textbf{1,134 ($-99.5\%$)} & 8,073 & 7,695 \\
 & \textsc{SplitTier-GT-APL} (GT Online) & $\times$ & 18.32 & 18.14 & 19.02 & 1,130 & 8,152 & 7,787 \\
\midrule
\textsc{freeinference} & \textsc{No-T2 (Radix-LRU)} & \checkmark & 51.58 & 51.58 & 51.58 & 0 & 195.8M & 195.8M \\
(656M blocks, & \textsc{Blind-PC+PC} (Uniform) & \checkmark & 60.12 & 57.69 & 60.12 & 64.34M & 116.7M & 116.7M \\
$C_1{=}16\text{K}, C_2{=}64\text{K}$) & \textsc{FreqGate-LRU} & $\times$ & 70.18 & 69.41 & 76.35 & 20.40M & 109.6M & 90.1M \\
 & \textsc{Sym-Landlord} (Uncapped) & $\times$ & 70.16 & 67.85 & 77.11 & 61.19M & 97.9M & 79.0M \\
 & \textsc{DepthGate-LRU} (GT) & $\times$ & \textbf{71.31} & \textbf{70.93} & \textbf{78.10} & 9.95M & 99.3M & 73.1M \\
 & \textbf{\textsc{ContigSplit-LRU}} & \checkmark & 67.97 & 67.59 & 73.22 & 9.94M ($-84.6\%$) & \textbf{94.8M} & 77.1M \\
 & \textbf{\textsc{ContigSplit-SR-LL}} & \checkmark & 68.92 & 68.46 & 74.16 & 12.06M ($-81.3\%$) & 101.5M & 83.5M \\
 & \textbf{\textsc{ContigSplit-APL}} & \checkmark & 68.34 & 68.04 & 73.83 & \textbf{7.85M ($-87.8\%$)} & 104.5M & 82.0M \\
 & \textsc{SplitTier-GT-APL} (GT Online) & $\times$ & 69.86 & 69.57 & 77.15 & 7.83M & 97.4M & \textbf{70.9M} \\
\midrule
\textsc{chutes} & \textsc{No-T2 (Radix-LRU)} & \checkmark & 54.11 & 54.11 & 54.11 & 0 & 11.87M & 11.87M \\
(604M blocks, & \textsc{Blind-PC+PC} (Uniform) & \checkmark & 37.20 & 19.66 & 37.20 & 181.02M & 14.92M & 14.92M \\
$C_1{=}16\text{K}, C_2{=}64\text{K}$) & \textsc{FreqGate-LRU} & $\times$ & 60.97 & 54.93 & 61.73 & 62.38M & 11.80M & 11.80M \\
 & \textsc{Sym-Landlord} (Uncapped) & $\times$ & 59.43 & 42.71 & 60.54 & 172.52M & 11.53M & \textbf{10.76M} \\
 & \textsc{DepthGate-LRU} (GT) & $\times$ & \textbf{61.06} & \textbf{60.43} & \textbf{61.78} & 6.50M & 11.80M & 11.80M \\
 & \textbf{\textsc{ContigSplit-LRU}} & \checkmark & 54.92 & 54.29 & 55.70 & 6.50M ($-96.4\%$) & \textbf{11.36M} & 11.10M \\
 & \textbf{\textsc{ContigSplit-SR-LL}} & \checkmark & 60.44 & 59.74 & 61.30 & 7.22M ($-96.0\%$) & 11.63M & 11.61M \\
 & \textbf{\textsc{ContigSplit-APL}} & \checkmark & 60.48 & 60.27 & 60.82 & \textbf{2.19M ($-98.8\%$)} & 11.58M & 11.57M \\
 & \textsc{SplitTier-GT-APL} (GT Online) & $\times$ & 59.56 & 59.37 & 59.85 & 1.90M & 11.46M & 11.37M \\
\bottomrule
\end{tabular}}
\end{table*}

Four core takeaways emerge from Table~\ref{tab:4trace}:
\begin{enumerate}[leftmargin=*,nosep]
  \item \textbf{Empirical Confirmation of Theorem~\ref{thm:blind}:} Uniform \textsc{Blind-PC+PC} performs dramatically worse than HBM-only serving on three of four NVMe traces: $-49.52\%$ vs.\ $+2.97\%$ on \textsc{Mooncake-Conv} ($-52.5\text{ pp}$), $-30.78\%$ vs.\ $+17.87\%$ on \textsc{Mooncake-Tool} ($-48.7\text{ pp}$), and $19.66\%$ vs.\ $54.11\%$ on \textsc{chutes} ($-34.5\text{ pp}$, and $-16.9\text{ pp}$ even in read-only $\LSR$).
  \item \textbf{Zero-MSA \textsc{ContigSplit} vs.\ Gap-Tolerant \textsc{DepthGate-LRU}:} Including gap-tolerant \textsc{DepthGate-LRU} exposes the exact value of MSA kernels vs.\ zero-MSA splitting. On \textsc{Mooncake-Conv} and \textsc{Mooncake-Tool}, zero-MSA \textsc{ContigSplit-LRU/APL} actually \emph{exceed} \textsc{DepthGate-LRU} in $\NetLSR$ ($3.97\%$ vs.\ $3.01\%$, $18.72\%$ vs.\ $17.47\%$) because prefix-closed HBM pins shared roots while spilling deep leaves. On \textsc{chutes}, zero-MSA \textsc{ContigSplit-APL} ($60.27\%$, $2.19\text{M}$ writes) essentially matches \textsc{DepthGate-LRU} ($60.43\%$, $6.50\text{M}$ writes) at $3.0\times$ fewer writes. On \textsc{freeinference} NVMe (heavy non-contiguous shared trees), gap-tolerant \textsc{DepthGate-LRU} achieves $70.93\%$ $\NetLSR$ ($9.95\text{M}$ writes) vs.\ zero-MSA \textsc{ContigSplit-SR-LL} ($68.46\%$, $+10.77\text{ pp}$ over \textsc{Blind-PC+PC}) and \textsc{ContigSplit-APL} ($68.04\%$, $7.85\text{M}$ writes), capturing $81\%$ of \textsc{DepthGate-LRU}'s $\NetLSR$ gain with zero MSA kernels while \textsc{ContigSplit-LRU} achieves the lowest \texttt{TurnP99} of all 11 policies ($94.8\text{M}$).
  \item \textbf{Massive Logical SSD Write Reduction ($87.8\%$--$99.5\%$ for \textsc{ContigSplit-APL}):} Relative to \textsc{Blind-PC+PC}, \textsc{ContigSplit-APL} reduces logical NVMe writes from $225{,}398 \to 1{,}067$ ($0.47\%$) on \textsc{Mooncake-Conv}, $216{,}705 \to 1{,}134$ ($0.52\%$) on \textsc{Mooncake-Tool}, $64.34\text{M} \to 7.85\text{M}$ ($12.2\%$) on \textsc{freeinference}, and $181.02\text{M} \to 2.19\text{M}$ ($1.21\%$) on \textsc{chutes}.
  \item \textbf{Failure of Uncapped \textsc{Sym-Landlord} and Reuse-Only \textsc{FreqGate}:} Uncapped \textsc{Sym-Landlord} trails \textsc{ContigSplit-APL} by $17.6\text{ pp}$ on \textsc{chutes} and $31$--$34\text{ pp}$ on Mooncake while incurring $7.8\times$--$201\times$ more logical writes.
\end{enumerate}

\subsection{3-Tier Gap-Tolerant Hierarchy (HBM+RDMA+NVMe) and Write--Latency Sweep}
\label{sec:eval_3tier}
\begin{figure*}[t]
  \centering
  \includegraphics[width=0.95\textwidth]{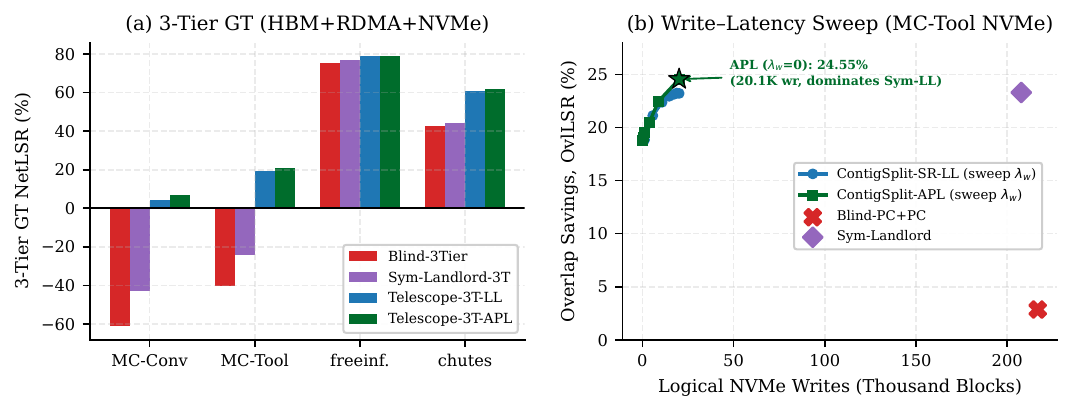}
  \caption{(a) 3-Tier gap-tolerant (HBM+RDMA+NVMe) $\NetLSR$ across all 4 traces. (b) Exact logical-write vs.\ $\OvlLSR$ sweep on \textsc{Mooncake-Tool} NVMe ($\lambda_w \in [0, 8]$); starred \textsc{ContigSplit-APL} ($\lambda_w=0$, $24.55\%$, $20.1\text{K}$ writes) strictly dominates \textsc{Sym-Landlord} in both dimensions.}
  \label{fig:3tier}
\end{figure*}

Evaluating a 3-tier gap-tolerant hierarchy (HBM $\to$ RDMA $\to$ NVMe, prefix closure disabled across all 3 tiers; $C_1/C_2/C_3 = 2\text{K}/8\text{K}/32\text{K}$ on Mooncake and $16\text{K}/64\text{K}/256\text{K}$ on \textsc{freeinference}/\textsc{chutes}; exact service-time \texttt{src\_tier} snapshots separated from post-eviction backing; Table~\ref{tab:3tier} and Fig.~\ref{fig:3tier}a), \textsc{Telescope-3Tier-APL} dominates both \textsc{Blind-3Tier-LRU} and \textsc{Sym-Landlord-3Tier} on every trace ($+68.02\text{ pp}$ on \textsc{Mooncake-Conv}, $+61.14\text{ pp}$ on \textsc{Mooncake-Tool}, $+3.70\text{ pp}$ on \textsc{freeinference}, $+19.29\text{ pp}$ on \textsc{chutes}), cutting logical Tier-3 NVMe writes by $81.1\%$ on \textsc{freeinference} ($42.12\text{M} \to 7.97\text{M}$) and $97.9\%$ on \textsc{chutes} ($151.22\text{M} \to 3.19\text{M}$).

Fig.~\ref{fig:3tier}b sweeps the write-gate multiplier $\lambda_w \in \{0, 0.25, 0.5, 1, 2, 4, 8\}$ on \textsc{Mooncake-Tool} NVMe using exact integer write counts. Every \textsc{ContigSplit} point strongly dominates \textsc{Blind-PC+PC} ($216.7\text{K}$ writes, $2.85\%$ $\OvlLSR$). Against uncapped \textsc{Sym-Landlord} ($207.7\text{K}$ writes, $23.29\%$ $\OvlLSR$), \textsc{ContigSplit-APL} at $\lambda_w=0$ achieves a strictly dominating operating point ($24.55\%$ $\OvlLSR$ at $20.1\text{K}$ writes---$10.3\times$ fewer writes and $+1.26\text{ pp}$ higher $\OvlLSR$), whereas \textsc{ContigSplit-SR-LL}'s sweep peaks at $23.24\%$ $\OvlLSR$ ($18.8\text{K}$ writes at $\lambda_w=0.25$, trading $0.05\text{ pp}$ $\OvlLSR$ for $11.0\times$ fewer writes).

\begin{table}[t]
\centering
\caption{3-Tier Gap-Tolerant (HBM+RDMA+NVMe, Copy-Keep) across all 4 production traces (exact service-time source snapshots).}
\label{tab:3tier}
\resizebox{\columnwidth}{!}{%
\begin{tabular}{llrrrrr}
\toprule
Trace & Policy & LSR\% & \textbf{NetLSR\%} & T2Wr(M) & \textbf{T3Wr(M)} & TurnP99 \\
\midrule
MC-Conv & \textsc{Blind-3Tier} & $-11.81$ & $-61.23$ & 0.23 & 0.18 & 13,311 \\
 & \textsc{Sym-LL-3Tier} & 9.24 & $-43.01$ & 0.24 & 0.19 & 12,348 \\
 & \textsc{Telescope-LL} & \textbf{10.88} & 4.29 & 0.05 & 0.01 & \textbf{11,831} \\
 & \textsc{Telescope-APL} & 7.75 & \textbf{6.79} & \textbf{0.01} & \textbf{0.00} & 12,825 \\
\midrule
MC-Tool & \textsc{Blind-3Tier} & 4.56 & $-40.21$ & 0.22 & 0.18 & 7,970 \\
 & \textsc{Sym-LL-3Tier} & 23.02 & $-24.07$ & 0.23 & 0.19 & 6,731 \\
 & \textsc{Telescope-LL} & \textbf{24.31} & 19.33 & 0.04 & 0.01 & \textbf{6,273} \\
 & \textsc{Telescope-APL} & 21.75 & \textbf{20.93} & \textbf{0.01} & \textbf{0.00} & 7,205 \\
\midrule
\textsc{freeinf.} & \textsc{Blind-3Tier} & 77.81 & 75.21 & 53.90 & 42.12 & 62.7M \\
(656M) & \textsc{Sym-LL-3Tier} & 79.60 & 76.73 & 63.62 & 44.18 & 57.4M \\
 & \textsc{Telescope-LL} & \textbf{79.70} & \textbf{78.94} & 21.60 & 9.36 & \textbf{55.9M} \\
 & \textsc{Telescope-APL} & 79.57 & 78.91 & \textbf{18.79} & \textbf{7.97} & 56.5M \\
\midrule
\textsc{chutes} & \textsc{Blind-3Tier} & 61.05 & 42.41 & 164.64 & 151.22 & 9.16M \\
(604M) & \textsc{Sym-LL-3Tier} & 63.36 & 43.99 & 174.50 & 156.27 & \textbf{6.50M} \\
 & \textsc{Telescope-LL} & 63.69 & 60.68 & 98.65 & 6.45 & 6.65M \\
 & \textsc{Telescope-APL} & \textbf{63.80} & \textbf{61.70} & \textbf{74.01} & \textbf{3.19} & 6.65M \\
\bottomrule
\end{tabular}}
\end{table}

\subsection{Physical GPU + Samsung NVMe Measurements and Datacenter Roofline}
\label{sec:eval_hw}
\begin{figure*}[t]
  \centering
  \includegraphics[width=0.96\textwidth]{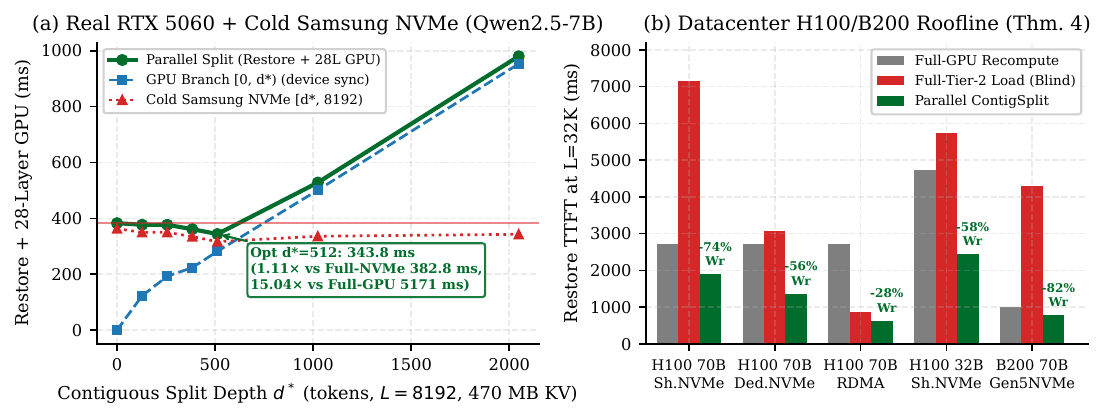}
  \caption{(a) Physical RTX~5060 + Samsung NVMe sweep on stock \texttt{Qwen2.5-7B-Instruct} ($L=8192$, $100\%$ checked top-1 agreement): wall-clock parallel split beats both full-NVMe ($1.11\times$) and full-GPU ($15.04\times$); the logged GPU branch breakdown reflects device-wide synchronization. (b) Analytical H100/B200 roofline at $L=32\text{K}$.}
  \label{fig:hw}
\end{figure*}

We build a physical proof-of-concept (\texttt{scripts/gpu\_nvme\_overlap\_bench.py}) on an NVIDIA RTX~5060 Laptop GPU (8\,GB VRAM) + Samsung NVMe SSD (\texttt{MZVL81T0HELB}, measured sequential read $2.39\text{ GB/s}$, pinned PCIe H2D $11.40\text{ GB/s}$) running stock \texttt{Qwen2.5-7B-Instruct} (4-bit NF4 weights, \texttt{bf16} SDPA, all 28 Transformer layers on GPU; untied vocabulary tables staged on CPU for $1.93\text{ GB}$ KV headroom). The I/O worker reads the pre-packed token-major suffix via chunked 16\,MB \texttt{os.pread} calls into pinned host memory, followed by layer-wise non-blocking H2D transfers into \texttt{DynamicCache}. Prior to each trial, we request OS page-cache eviction via \texttt{posix\_fadvise(POSIX\_FADV\_DONTNEED)} (an advisory kernel hint; actual read bandwidth matched cold-disk sequential throughput). Primary wall-clock timing covers \emph{KV restore + 28-layer GPU prefill through the next-token hidden state} (the CPU-offloaded \texttt{lm\_head} projection runs outside the GPU timer to verify next-token top-1 agreement on the first trial of each split point). Note that the logged GPU branch breakdown in Fig.~\ref{fig:hw}a used device-wide \texttt{torch.cuda.synchronize()} (which can include cross-stream wait on the concurrent H2D stream; our primary hardware comparison therefore relies on end-to-end wall-clock restore + 28-layer GPU time, and the released benchmark scripts have been updated to per-stream CUDA events for future runs).

\paragraph{Depth-Linear Marginal Compute.}
Measuring 16 consecutive 512-token chunks across $d \in [0, 7680]$ ($L=8192$, total KV $= 469.8\text{ MB}$ at $56.0\text{ KB/tok}$) yields $t_{\mathrm{comp}}(d) = 284.67 + 21.810\,(d/1000)\text{ ms}$ ($R^2 = 0.99870$).

\paragraph{Parallel Split Win ($B{=}1, L{=}8192$) and Compute-Bound Boundary ($B{=}4, L{=}4096$).}
At $B=1, L=8192$ (Fig.~\ref{fig:hw}a), even on a compute-constrained 4-bit laptop GPU, parallel split at $d^* = 512$ reaches \textbf{$343.8\text{ ms}$} wall-clock restore + 28-layer GPU time, beating both full GPU recompute ($5170.7\text{ ms}$, $15.04\times$) and full NVMe load ($382.8\text{ ms}$, $1.113\times$ / $-10.2\%$) with a theoretical payload-byte write reduction of $d^*/L = 6.2\%$. Across all 8 split depths, the checked output achieves \textbf{$100\%$ next-token top-1 agreement} ($\cos \ge 0.99996$, max \texttt{bf16} logit difference $0.208$) on stock \texttt{transformers} SDPA. Conversely, under $B=4, L=4096$ ($939.5\text{ MB}$ total KV), 4-bit NF4 laptop compute saturates early so the full sweep optimum is $d^*=0$ (full NVMe, $620.5\text{ ms}$ vs.\ $8966.3\text{ ms}$ full-GPU), with $d^*=512$ ($1032.2\text{ ms}$, $12.5\%$ payload reduction) as the fastest non-zero split; all 4 concurrent sessions achieve $100\%$ checked top-1 agreement ($\cos \ge 0.999995$) across all 7 splits. Placing this compute-saturated boundary alongside the $B=1$ win confirms Theorem~\ref{thm:overlap}: optimal $d^*$ tracks the physical compute-to-I/O ratio.

\paragraph{Datacenter H100/B200 Roofline (Table~\ref{tab:roofline}, Fig.~\ref{fig:hw}b).}
Evaluating Theorem~\ref{thm:overlap} with exact Transformer FLOPs and KV-byte counts on FP16/FP8 Tensor Cores shifts $d_{\mathrm{int}}^*$ deep into the prompt ($9\text{K}$--$26.8\text{K}$ of $32\text{K}$ tokens): on 4$\times$H100 FP16 Llama-3-70B ($320\text{ KB/tok}$) with dedicated $3.5\text{ GB/s}$ NVMe, parallel split cuts $32\text{K}$ restore time from $2725\text{ ms}$ (GPU) and $3068\text{ ms}$ (NVMe) down to \textbf{$1360\text{ ms}$} ($2.00\times$ vs.\ GPU, $2.26\times$ vs.\ NVMe, $55.7\%$ payload write reduction). On B200-FP8 with shared Gen5 NVMe ($2.5\text{ GB/s}$), even though full-NVMe ($4295\text{ ms}$) is $4.3\times$ slower than full-GPU ($999\text{ ms}$), parallel split at $d^*=26{,}816$ still beats full-GPU ($783\text{ ms}$, $-21.6\%$, $81.8\%$ write reduction).

\begin{table}[t]
\centering
\caption{Datacenter Roofline (Theorem~\ref{thm:overlap}) at $L=32\text{K}$ tokens (ms).}
\label{tab:roofline}
\resizebox{\columnwidth}{!}{%
\begin{tabular}{lrrrrrr}
\toprule
Regime (Model $|$ Tier-2 BW) & $d_{\mathrm{int}}^*$ & GPU & IO & \textbf{ParSplit} & vs.\ IO & WrSav \\
\midrule
H100 70B $|$ Sh.\ NVMe (1.5G) & 24,128 & 2725 & 7158 & \textbf{1887} & 3.79$\times$ & 73.6\% \\
H100 70B $|$ Ded.\ NVMe (3.5G) & 18,240 & 2725 & 3068 & \textbf{1360} & 2.26$\times$ & 55.7\% \\
H100 70B $|$ RDMA (12.5G) & 9,024 & 2725 & 859 & \textbf{623} & 1.38$\times$ & 27.5\% \\
H100 32B $|$ Sh.\ NVMe (1.5G) & 18,880 & 4723 & 5727 & \textbf{2435} & 2.35$\times$ & 57.6\% \\
B200 70B $|$ Gen5 NVMe (2.5G) & 26,816 & 999 & 4295 & \textbf{783} & 5.49$\times$ & 81.8\% \\
\bottomrule
\end{tabular}}
\end{table}

\subsection{Event-Accurate Closed-Loop True-CRN Queueing Study}
\label{sec:eval_crn}
In steady state, multi-turn sessions with mean turns $\bar{J}$, response time $\bar{R}$, and $J-1$ inter-turn think times $Z$ obey Little's Law $N = \lambda_{\mathrm{turn}}\bar{R} + \lambda_{\mathrm{session}}(\bar{J}-1)Z$. We build an \textbf{event-accurate True-CRN} two-resource (1 FIFO GPU engine + 1 shared NVMe SSD channel) simulator (\texttt{src/closed\_loop\_2tier\_crn.cpp}): piecewise-rate session arrivals (2.5$\times$ burst over $t \in [30, 60]\text{ s}$, horizon $120\text{ s}$) and $J-1$ per-turn think times ($Z=3.0\text{ s}$ mean) are pre-generated once per seed and passed identically to all 7 policies (including a paired serial ablation \textsc{ContigSplit-Serial}, totaling 20 seeds $\times$ 2 workloads $\times$ 5 rates $\times$ 7 policies $= 1{,}400$ paired runs). HBM/Tier-2 lookups occur strictly at \emph{service start} $t_{\mathrm{start}} \ge t_{\mathrm{arr}}$, HBM evictions/insertions commit at \emph{completion} $t_{\mathrm{done}}$, and Tier-2 blocks become readable only after their async NVMe write completes ($t_{\mathrm{ready}} \le t_{\mathrm{start}}$). We enforce three explicit window conventions: (i)~P99 TTFT and SLA exceedance ($\ge 5.0\text{ s}$) are computed over all turns arriving in $[0, 120\text{ s})$ (including turns draining after $120\text{ s}$); (ii)~in-window completed throughput (\texttt{Tput}) counts strictly turns with $t_{\mathrm{done}} \le 120\text{ s}$ (\texttt{Cens\%} reports the post-horizon fraction); and (iii)~logical SSD writes (\texttt{SSDWr}) count all write operations initiated during $[0, 120\text{ s})$ (some async writes may finish after $120\text{ s}$).

\begin{figure*}[t]
  \centering
  \includegraphics[width=0.98\textwidth]{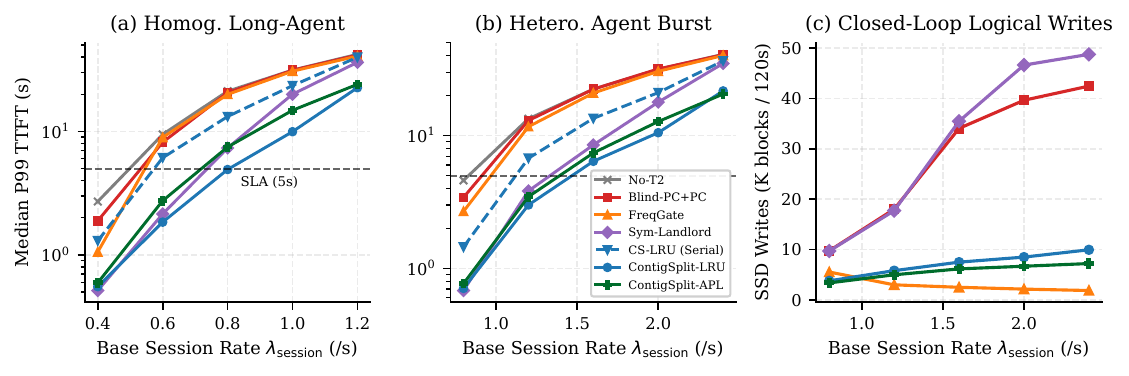}
  \caption{1,400-run event-accurate True-CRN two-resource (GPU + shared NVMe) closed-loop study (20 paired seeds/point, including paired serial ablation \textsc{CS-LRU (Serial)}). (a--b) Median P99 TTFT over all turns arriving in $[0, 120\text{ s})$ (including post-horizon drain); (c) Logical SSD writes initiated during $[0, 120\text{ s})$ under \textsc{Hetero-Burst}.}
  \label{fig:crn}
\end{figure*}

Table~\ref{tab:crn} and Fig.~\ref{fig:crn} demonstrate both end-to-end gains and the isolated contribution of causal overlap:
\begin{itemize}[leftmargin=*,nosep]
  \item \textbf{End-to-End Stability \& In-Window Throughput:} At \textsc{Homog} $0.6/\text{s}$, \textsc{Blind-PC+PC} exceeds $5\text{ s}$ in $19/20$ seeds ($8.16\text{ s}$, $3.45\text{ t/s}$), whereas \textsc{ContigSplit-LRU} achieves \textbf{$0/20$} ($1.84\text{ s}$, $-77.4\%$; $3.87\text{ t/s}$; $-52.2\%$ writes). At $0.8/\text{s}$, \textsc{ContigSplit-LRU} halves SLA exceedance ($10/20$ vs.\ $20/20$), cuts P99 by $76.2\%$ ($4.91\text{ s}$ vs.\ $20.60\text{ s}$), raises in-window throughput by \textbf{$+48.0\%$} ($5.21$ vs.\ $3.52\text{ t/s}$; $+54.7\%$ at $1.0/\text{s}$, $5.63$ vs.\ $3.64\text{ t/s}$), and cuts logical SSD writes by $69.3\%$. Under \textsc{Hetero} $1.2/\text{s}$, \textsc{ContigSplit-LRU} reduces SLA exceedance from $18/20 \to \textbf{0/20}$ ($3.00\text{ s}$ vs.\ $12.99\text{ s}$, $7.02$ vs.\ $5.68\text{ t/s}$); at $2.0/\text{s}$, it raises in-window throughput by \textbf{$+43.1\%$} ($9.60$ vs.\ $6.71\text{ t/s}$; censoring $20.0\% \to 6.8\%$), while \textsc{ContigSplit-APL} cuts logical SSD writes by $83.1\%$ ($6.7\text{K}$ vs.\ $39.6\text{K}$).
  \item \textbf{Paired Causal-Overlap Ablation (\textsc{ContigSplit-Serial} vs.\ \textsc{ContigSplit-LRU}):} Holding the exact cache policy, admission gate, and seeds identical and disabling only parallel shallow-recompute $\Vert$ Tier-2 read raises SLA exceedance from $0/20 \to 13/20$ at \textsc{Homog} $0.6/\text{s}$ ($1.84\text{ s} \to 6.11\text{ s}$) and $0/20 \to 16/20$ at \textsc{Hetero} $1.2/\text{s}$ ($3.00\text{ s} \to 6.75\text{ s}$), while reducing in-window throughput by $22.3\%$ at \textsc{Homog} $0.8/\text{s}$ ($5.21 \to 4.05\text{ t/s}$) and $18.0\%$ at \textsc{Hetero} $2.0/\text{s}$ ($9.60 \to 7.87\text{ t/s}$). Thus, depth-filtered offloading and intra-request causal overlap contribute distinct, compounding gains.
\end{itemize}

\begin{table}[t]
\centering
\caption{Selected operating points from the 1,400-run event-accurate True-CRN study (20 paired seeds). \texttt{MedP99} covers all turns arriving in $[0, 120\text{ s})$ (including post-horizon drain); \texttt{Tput} counts strictly $t_{\mathrm{done}} \le 120\text{ s}$ (\texttt{Cens\%} = post-horizon fraction); \texttt{SSDWr} counts logical writes initiated in $[0, 120\text{ s})$.}
\label{tab:crn}
\resizebox{\columnwidth}{!}{%
\begin{tabular}{llrrrrr}
\toprule
Workload ($\lambda_{\mathrm{sess}}$) & Policy & SLA$>$5s & MedP99(s) & Tput(t/s) & Cens\% & SSDWr(K) \\
\midrule
Homog (0.6/s) & \textsc{No-T2} & 20/20 & 9.446 & 3.27 & 5.6 & 0.0 \\
 & \textsc{Blind-PC+PC} & 19/20 & 8.161 & 3.45 & 3.8 & 13.4 \\
 & \textsc{Sym-Landlord} & 0/20 & 2.146 & 3.86 & 0.1 & 14.3 \\
 & \textsc{ContigSplit-Serial} & 13/20 & 6.115 & 3.74 & 1.1 & 6.3 \\
 & \textbf{\textsc{ContigSplit-LRU}} & \textbf{0/20} & \textbf{1.843} & \textbf{3.87} & \textbf{0.1} & 6.4 \\
 & \textbf{\textsc{ContigSplit-APL}} & 1/20 & 2.745 & 3.86 & 0.1 & \textbf{5.4} \\
\midrule
Homog (0.8/s) & \textsc{Blind-PC+PC} & 20/20 & 20.595 & 3.52 & 14.2 & 28.7 \\
 & \textsc{Sym-Landlord} & 15/20 & 7.331 & 4.89 & 2.5 & 27.6 \\
 & \textsc{ContigSplit-Serial} & 20/20 & 13.177 & 4.05 & 8.9 & 7.6 \\
 & \textbf{\textsc{ContigSplit-LRU}} & \textbf{10/20} & \textbf{4.911} & \textbf{5.21} & \textbf{0.5} & 8.8 \\
 & \textbf{\textsc{ContigSplit-APL}} & 17/20 & 7.472 & 4.86 & 2.6 & \textbf{6.8} \\
\midrule
Hetero (1.2/s) & \textsc{No-T2} & 19/20 & 13.383 & 5.60 & 8.2 & 0.0 \\
 & \textsc{Blind-PC+PC} & 18/20 & 12.985 & 5.68 & 7.8 & 18.0 \\
 & \textsc{Sym-Landlord} & 1/20 & 3.830 & 7.00 & 0.1 & 17.7 \\
 & \textsc{ContigSplit-Serial} & 16/20 & 6.751 & 6.54 & 2.5 & 5.6 \\
 & \textbf{\textsc{ContigSplit-LRU}} & \textbf{0/20} & \textbf{3.003} & \textbf{7.02} & \textbf{0.1} & 5.8 \\
 & \textbf{\textsc{ContigSplit-APL}} & 2/20 & 3.465 & 7.01 & 0.1 & \textbf{5.0} \\
\midrule
Hetero (2.0/s) & \textsc{Blind-PC+PC} & 20/20 & 31.779 & 6.71 & 20.0 & 39.6 \\
 & \textsc{Sym-Landlord} & 20/20 & 17.853 & 8.64 & 10.9 & 46.6 \\
 & \textsc{ContigSplit-Serial} & 20/20 & 21.078 & 7.87 & 14.3 & 7.4 \\
 & \textbf{\textsc{ContigSplit-LRU}} & 20/20 & \textbf{10.520} & \textbf{9.60} & \textbf{6.8} & 8.5 \\
 & \textbf{\textsc{ContigSplit-APL}} & 20/20 & 12.757 & 9.21 & 8.4 & \textbf{6.7} \\
\bottomrule
\end{tabular}}
\end{table}

\section{Related Work}
\label{sec:related}
\paragraph{Prefix Caching Foundations.}
vLLM~\cite{kwon2023vllm} and SGLang~\cite{zheng2024sglang} established paged HBM management and RadixAttention prefix-closed LRU eviction. Prior work on single-tier prefix caching~\cite{zhang2026convexity} formalized the depth-linear convexity law $c(d) = \alpha + \beta d$, the price of HBM prefix-closure, and gap-tolerant APL. The present paper addresses distinct multi-tier phenomena: how lower-tier residency caps upper-tier marginal eviction cost via the Exact $K$-Tier Telescoping Law (causing uncapped single-tier Landlord extensions to fail by $\Omega(c_{\max}/\tau_r)$), and how keeping HBM prefix-closed enables \emph{intra-request} parallel shallow-recompute $\Vert$ deep-restore without MSA kernels.

\paragraph{Multi-Tier KV Offloading and SSD Write Reduction.}
Mooncake~\cite{qin2025mooncake}, CachedAttention~\cite{gao2024cachedattention}, LMCache~\cite{liu2025lmcache}, and CacheGen~\cite{liu2024cachegen} offload KV caches across DRAM, RDMA, and SSDs. Recent 2026 systems target complementary dimensions of SSD-backed serving:
\begin{itemize}[leftmargin=*,nosep]
  \item \textbf{Gandalf~\cite{irawan2026gandalf}} places full-attention KV caches vs.\ linear-attention and sliding-window states across storage tiers to reduce flash wear (estimating $7.3\times$ average flash-lifetime gain in the authors' evaluation). Our depth-linear cut operates on a complementary axis (\emph{token depth within} full-attention layers); combining both filters on hybrid architectures is a promising direction for future evaluation.
  \item \textbf{py-kvcache~\cite{kanichai2026pykvcache}} characterizes external NVMe break-even points in vLLM and introduces scheduler-aware \emph{inter-request} preloading during queueing. \textsc{ContigSplit} instead formalizes \emph{intra-request} causal depth splitting ($[h_1, s_2) \Vert [s_2, e_2)$) and multi-tier telescoping value decomposition; joint ablation of preloading and intra-request splitting in vLLM is important future systems work.
  \item \textbf{Tutti~\cite{qiu2026tutti}} accelerates SSD KV transfer via a GPU-direct \texttt{io\_uring} object store and slack-aware scheduling. Tutti provides a high-throughput I/O substrate, whereas \textsc{ContigSplit} determines \emph{which} prefix segment to recompute vs.\ offload and restore.
\end{itemize}

\section{Limitations and Conclusion}
\label{sec:conclusion}
\paragraph{Limitations.}
First, our physical GPU+NVMe experiment runs 4-bit NF4 \texttt{Qwen2.5-7B-Instruct} on a single RTX~5060 laptop GPU (where $B=4$ saturates compute early) rather than a multi-GPU H100/B200 cluster; we therefore present it as a functional causal-exactness and single-request overlap check paired with analytical H100/B200 rooflines. Second, our large-trace simulations use $S=64$-sampled Landlord and measure logical block write volume rather than physical NAND write amplification, and our theoretical guarantees in Theorem~\ref{thm:telescope}(b) and Theorem~\ref{thm:online} are proved in the weighted single-object demand-paging model rather than for eviction-time batched prefix paths. Third, direct integration of \textsc{ContigSplit} into production vLLM/SGLang schedulers (and joint ablations with py-kvcache preloading, Tutti I/O, and Gandalf layer filtering) remains essential follow-up systems work.

\paragraph{Conclusion.}
Multi-tier LLM prefix caching should not treat shallow and deep KV blocks uniformly. By decomposing depth-linear recompute cost via the Exact $K$-Tier Telescoping Identity ($c(b) = \sum_{m=1}^K v_m(b)$), keeping HBM 100\% stock prefix-closed, and serving gated contiguous deep suffixes from Tier-2 for parallel GPU$\Vert$DMA restore, \textsc{ContigSplit} turns prefix-closure from a single-tier bottleneck into a zero-MSA multi-tier asset---improving $\NetLSR$, eliminating burst queueing SLA collapse at key operating points, raising in-window completed throughput, and cutting logical NVMe write volume by $87.8\%$--$99.5\%$ under \textsc{ContigSplit-APL}.

\bibliographystyle{plain}
\bibliography{references}

\end{document}